\documentclass[
article,
superscriptaddress,
tightenlines,
aps,
twocolumn,
prx,
]{revtex4-2}

\usepackage{amsmath}
\usepackage{amssymb}
\usepackage{indentfirst}
\usepackage{amsthm}
\usepackage{chngcntr}
\usepackage{array}
\usepackage{dcolumn}
\usepackage{tabularray}
\usepackage{multirow}
\usepackage{float}
\usepackage{graphics}
\usepackage{graphicx}
\usepackage[colorlinks=true,linkcolor=blue,urlcolor=blue,citecolor=blue,anchorcolor=blue]{hyperref}
\UseRawInputEncoding

\begin{document}

\title{
The Information Content of Network Dynamics across Scales
}

\author{Cosimo Agostinelli}
\affiliation{Aix-Marseille Univ, Univ Toulon, CNRS, CPT,
Turing Center for Living Systems, 13009 Marseille, France}
\author{Bernardo Pereira}
\affiliation{Dipartimento di Scienze Matematiche, Politecnico di Torino, Turin, Italy}
\author{Alain Barrat}
\affiliation{Aix-Marseille Univ, Univ Toulon, CNRS, CPT,
Turing Center for Living Systems, 13009 Marseille, France}
\author{Giovanni Petri}
\affiliation{Network Science Institute, Northeastern University London, London, UK}

\date{\today}

\begin{abstract}

Complex systems display multiple scales of organization and dynamical evolution:
particular structures or behaviors may appear only at specific resolutions while being invisible at others, 
suggesting the presence of multiple informative levels of description.
When modeling complex systems with networks, exploring scales is effectively operationalized by renormalization techniques.
However, current approaches mostly consider network structures in themselves, disregarding the dynamical processes that networks often support.
Here, we address this gap and put forward a pipeline combining coarse-graining with an information-theoretic perspective to probe multivariate systems across scales.
By analyzing empirical data of neural activity and several models of processes on networks, we show that coarse-grained descriptions of modular systems exhibit emergent behaviors---such as causal decoupling and downward causation---highlighting the presence of intrinsic scales.
Further, we observe a trade-off between predictability and reconstruction under coarse-graining: coarser scales lead to a more predictable dynamics but worsen the inference of the network topology from dynamics.
Analytical calculations for Gaussian processes uncover the role of coarse-graining as a noise filter, explaining the observed information gain.
Finally, we compare a structure-driven coarse-graining that leverages the actual wiring and a dynamics-driven one, which relies only on the observed time series data and is thus more generally applicable.
The framework we propose establishes a general approach to detect emergent phenomena in complex systems.
Additionally, our results highlight the scale-dependent nature of information, with implications ranging from network inference, to higher-order interactions and neural computation.

\end{abstract}

\maketitle

\section{Introduction}

A characteristic hallmark of complex systems is the presence of multiple scales of evolution, in both spatial and temporal domains.
For example, the brain can be studied at the level of neuronal circuits, of brain regions or even considering whole-brain dynamics \cite{Deco2008,Bassett2017,Betzel2017,Zheng2020,Presigny2022}, and the spreading of an epidemic ranges from local contagion all the way up to global diffusion \cite{Watts2005,Balcan2009,Colosi2022}.
However, not all scales are equivalent.
Some of them can emerge as convenient levels of description, providing unique information that would otherwise remain hidden.
In such cases, details about finer scales become irrelevant to the understanding of the phenomenon, as the latter admits a full and coherent description at that specific resolution \cite{barnett2023}.

In complexity science, as well as in statistical physics, the objects of interest are typically composed of a large number of interacting units, and the problem of exploring and crossing different scales can be translated into the coarse-graining of
degrees of freedom---an idea that traces back to Wilson's renormalization group \cite{Kadanoff1966,Wilson1974}.
Such dimensionality reduction is further motivated by evidence showing that high dimensional systems can be often described by effective low dimensional objects \cite{Mastrogiuseppe2018, Laurence2019, Valdano2019, Prasse2022, Thibeault2024}.
These considerations stimulated the interest in extending the concepts of the renormalization group to heterogeneous systems, giving rise in particular to the field of network renormalization \cite{Song2005,Gfeller2007,Radicchi2008,Radicchi2009,GarciaPerez2018,Boguna2021,Chen2023,Garuccio2023,Villegas2023,Zhang2025,Gabrielli2025}, of relevance to the wide range of complex systems
that can be represented by networks.

Though a variety of methods have been proposed in this context, the majority focuses on the network structure.
However, the elements represented by the nodes of a network
are typically not static objects: most often, they correspond to dynamical units interacting with each other and whose
internal state evolves in time. Examples range from neurons in the brain to individuals in a social network, whose opinions can evolve
through discussions with other individuals.
When coarse-graining such complex systems, it is thus 
necessary not only to take into account the structure of the
connections between the system's elements (the network structure),
but also the nodes' internal states and their dynamics.
A renormalization or coarse-graining procedure should thus
define a way not only to merge nodes, but also to combine
their internal states.

Previous studies taking into account this requirement have considered network dynamics as a set of equations whose main features (e.g., critical points) should be preserved along renormalization, and devised methods specifically tailored to fulfill this requirement \cite{Schmidt2025,Chen2025,Yi2025,Kim2025,Leyang2026,Guadagnuolo2026}.
In most empirical settings, however, these equations are unknown: one observes only the nodes' signals, and often not even the network that couples them.

To address this difficulty, we adopt a more data-oriented perspective, which does not
require knowledge of such dynamical equations. Indeed, we simply
consider that each node is endowed with a signal time series 
(representing its internal state's temporal evolution), 
generated by a (possibly unknown) 
process unfolding on the underlying network.
We will therefore consider coarse-graining procedures that merge
nodes and their time series, providing for each group of
merged nodes a ``macroscopic'' time series. These new, coarse-grained time series can then be analyzed at each scale of the
coarse-graining, potentially uncovering patterns that are 
absent or not detectable at a finer resolution.
Although recent work has started exploring this approach \cite{Vegue2023, FernandezIriondo2026, Rajpal2026}, a principled and systematic study of such procedures is still lacking.

Once coarse representations of a complex system have been obtained (or when data are intrinsically recorded at a coarser scale than the underlying dynamics),
they can be investigated using the rich toolkit of information theory~\cite{rosas2020}. In particular, concepts such as group synergy and causal emergence have been recently formalized, making the ``more is different'' philosophy operationally testable \cite{rosas2020,Mediano2025,rosas2024,Hoel2013,hoel2017,klein2020,Hoel2025,Comolatti2025}.
This line of research provided not only concepts but also practical criteria to assess the informational organization of a multivariate system.
Moreover, the absence of any model-specific assumption makes these theories widely applicable, especially in the data-driven context
we consider where evolution equations are not necessarily known.
We also note that, although the goals of renormalization and multivariate information theory are similar in spirit \cite{rosas2024,rosas2025}, these two domains are still largely progressing separately, making a unified framework on the emergence of information across scales very desirable.

Here, we make a step in this direction by combining network renormalization and coarse-graining ideas with an information-theoretic analysis of nodes' signals across scales.
To this aim, we put forward a coarse-graining framework acting
both on network structure and nodes' dynamics. At each scale,
the coarse-graining procedure defines which nodes are merged,
producing a \textit{macronode} for each set of merged nodes.
Importantly, the procedure includes a protocol to obtain each
macronode's time series, by combining the signals 
of the underlying microscopic nodes. By computing several
information-theoretic measures involving microscopic and
macroscopic time series, we address two complementary questions:
(i) how does the informative content of macronode variables evolve 
along the scale of the coarse-graining, and
(ii) how much information on the structure does the
dynamics contain, at each scale.

We first showcase the effectiveness of our framework on data of neural activity, in which the underlying actual network is not known, showing that our procedure yields emergent patterns and interesting insights even in that case.
We then consider synthetic data generated by several dynamical processes on known network structures. For this, and unlike previous works focusing on scale-invariance \cite{GarciaPerez2018,Villegas2023,Meshulam2019,Nurisso2025,Poggialini2025}, we consider structures with a characteristic, well-defined scale, showing that our framework recovers the planted mesoscopic structure.
Moreover, the knowledge of the ground truth network structure makes
it possible to investigate the interplay between structure and dynamics across scales by comparing the structure of interactions between nodes inferred from the observed dynamics at each given scale with the corresponding coarse-grained structure of the actual network. For a specific dynamical process, 
analytical tractability makes it possible to derive theoretical predictions to show that inferring a network from pairwise temporal correlations is itself a coarse-graining, at an effective diffusion time set by the dynamics, which blurs the finest scales of the system. In turn, this sheds light on the mechanism behind the emergence of information in modular systems.

Overall, the framework we put forward sets the ground for a general approach to emergent phenomena in complex systems.
Additionally, it offers a new perspective on major issues in complex systems---such as network inference and higher-order interactions---by framing them as scale-dependent questions, thereby opening a broad range of research avenues for future work.

\begin{figure*}[ht!]
    \centering
    \includegraphics[width=\textwidth]{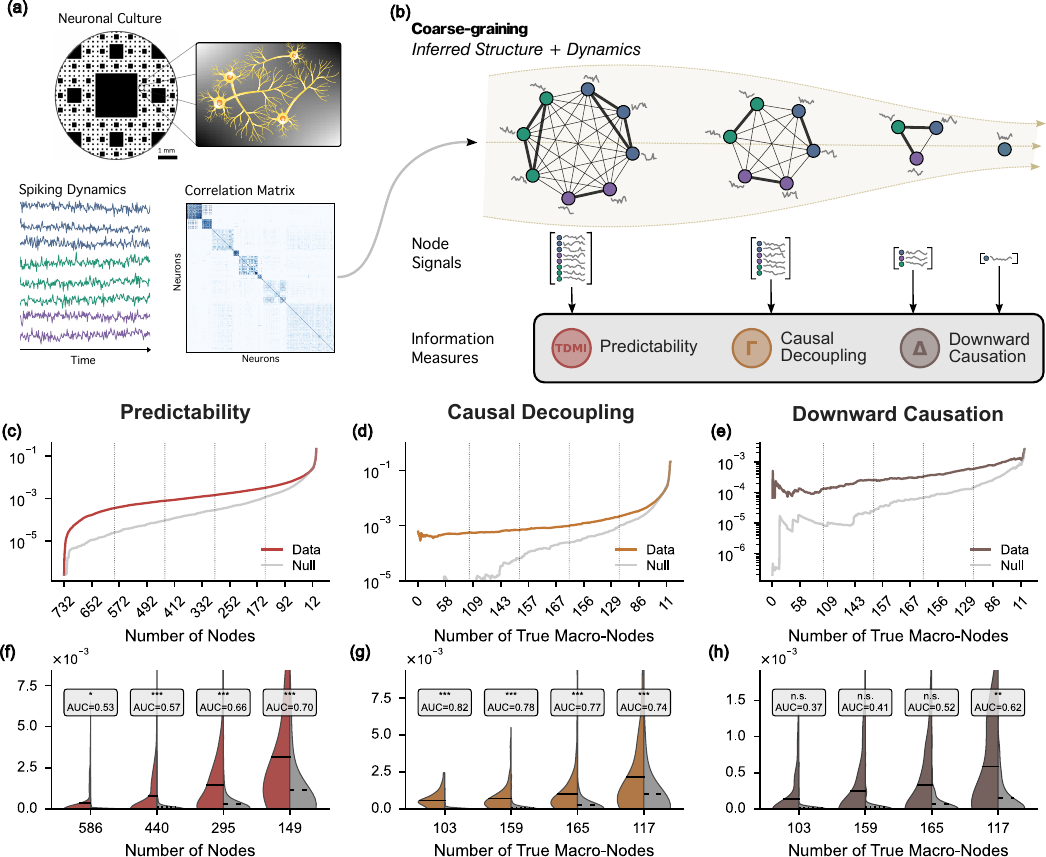}
    \caption{\textbf{Sketch of the framework and analysis of neural dynamics.}
            \textbf{(a)} Spiking neurons in \textit{in vitro} cultures provide a natural testbed for our framework. We build a correlation network from neural activity via STTC \cite{Cutts2014} and use a Laplacian-based coarse-graining \cite{Villegas2025,FernandezIriondo2026} to scan the system at multiple scales \textbf{(b)}. Information can then be extracted from signals at every resolution scale. \textbf{(c-e)} Coarse-graining increases predictability (TDMI), causal decoupling ($\Gamma$) and downward causation ($\Delta$), indicating the presence of more information at coarser scales.
            Information theoretic measures are averaged over the macronode population for data and null model, at each scale, in log-scale.
            \textbf{(f-h)} Distributions of the various information theoretic measures at four levels of coarse-graining ($\simeq 20,40,60,80\%$), indicated by vertical dotted lines in \textbf{(c-e)}.
            Predictability is computed for all macronodes in each compressed network ($N$), whereas $\Gamma$ and $\Delta$ are defined only for ``true" macronodes (whose number is given by $N_{macro}$), i.e., for nodes resulting from a merger of at least two nodes (see also SM).
            Statistical test: one-sided Mann-Whitney U test (data $>$ null), Holm-corrected across the four $N$ values shown in each panel; stars: $^*p<0.05$, $^{**}p<0.01$, $^{***}p<0.001$, n.s. = not significant. AUC: probability that a random data element exceeds a random null element (0.5 = no difference). Y-axis truncated at the 99th percentile of the pooled values.
            }
    \label{fig:sketch_and_neuro_results}
\end{figure*}

\section{Probing information across scales}

The starting point of our framework is a network $G$, assumed to represent the elements of a complex system as its nodes, and their interconnections as its links. As described above, each node is endowed with a time series representing its internal evolution, which we will consider in discrete time for simplicity. 

In some contexts in fact, the only available data concerning the system is given by the nodal signals' time series, while the 
actual set of connections between nodes is unknown (e.g., for 
brain activity or financial data).
Several ways to infer an effective network between the nodes
can then be used \cite{Brugere2018,Peixoto2019,Peixoto2025a,Peixoto2025b,Stetter2012,Po2025}, for instance,
measuring and thresholding correlations between the time-series
of nodes to determine their effective connectivity. It is then
possible to use the effective network as a starting point
of the coarse-graining framework we propose (Fig. \ref{fig:sketch_and_neuro_results}a-b).
The rationale behind this approach is that local errors in the inference of the actual network structure may be counterbalanced by the subsequent coarse-graining, thus becoming irrelevant at coarser scales.

\paragraph{Coarse-graining.}

As our focus is on the information content of the dynamical signal
carried by the nodes, rather than on the nodes themselves, 
we will consider a coarse-graining scheme based on the
Laplacian operator. Indeed, the Laplacian operator $L$ bridges network structure and dynamics \cite{Aygun2011,Gabrielli2025}, a feature that is preserved across scales \cite{Guadagnuolo2026}.
The recently introduced and widely applied Laplacian Renormalization Group (LRG) \cite{Villegas2023} stands 
thus as a natural candidate for defining such a coarse-graining.
However, we discuss in the Supplementary Material (SM) how this procedure presents a structural issue, with respect to the cases
we consider here. Namely, at most scales, 
it merges large numbers of nodes into few macronodes, and many other macronodes are simply micronodes that have been preserved by the renormalization. This becomes a critical issue as most node
signals have simply not been coarse-grained even in the
resulting compressed network.

We thus consider here an alternative Laplacian-based technique recently introduced in \cite{FernandezIriondo2026}, related to the LRG, that we describe briefly below. In this approach, we define
for each pair of nodes $i$ and $j$ in the network $G$ their
 \textit{communication distance} $D_{ij}$ \cite{Villegas2025}:
\begin{equation}
    D_{ij}(\tau) = ( 1 - \delta_{ij} ) / K_{ij}(\tau) \ ,
    \label{eq:communication_distance}
\end{equation}
where $K(\tau) = e^{-\tau L}$ is the network propagator and $\tau$ is the diffusion time \cite{Villegas2022,Villegas2023}.
$D_{ij}(\tau)$ represents how close nodes $i$ and $j$ are from the perspective of a diffusive process that evolved for a time $\tau$.
Thanks to its ultra-metric properties, $D_{ij}(\tau)$ can be used to inform a hierarchical clustering, a fact that has been previously exploited to detect communities in networks \cite{Villegas2025}.
Interestingly for our purposes, such clustering can also be interpreted as a hierarchy of partitions, thus inherently defining a coarse-graining rule.

The structural coarse-graining procedure we put forward is thus defined
\textit{for the network structure, i.e., for the nodes,} by the following steps:
\textit{(0)} build the hierarchical clustering of the network based on the communication distance; here we use an average linkage method to perform this clustering;
\textit{(i)} set a threshold $d$; 
\textit{(ii)} group together nodes that are less distant than $d$ from each other; 
\textit{(iii)} replace each group with a single macronode that inherits all links from the nodes it contains. This creates a 
network $G_d$ between macronodes.
It is worth noting here that the scale of the coarse-graining 
is tuned by $d$: increasing $d$ leads to a compressed network
with a decreasing number of nodes. The process we consider is however not iterative: a macronode is always defined as a group of
nodes in the original network $G$, rather than from an aggregation at a different value of $d$.

The crucial step we add to this procedure concerns how to assign a signal to each macronode: we define 
the time series associated with a macronode as a function $f$ of the signals of the original nodes (of $G$) composing the macronode
(that we will sometimes call ``micronodes'').
The choice of $f$ depends in general on the type of data considered. Note that, as we consider dynamical processes evolving in discrete time steps $t=0,1,...$, 
$f$ is applied at each $t$.

In this procedure, both the nodes and their time series are thus merged, at a scale tuned by $d$, to obtain a coarse-grained network between macronodes, each being endowed with a time-series obtained as a combination of its micronodes' signals. 
We can thus obtain a full scan of the 
scales of the system by gradually increasing $d$, with a clear mapping at each scale 
from the original system (network and dynamics) to its coarse-grained version.

We note here that the choice of $\tau$ is important, as it sets the finest scale from which the coarse-graining starts.
If $\tau$ is too large, small-scale details may be lost because all nodes connected by diffusion within time $\tau$ become close to one another.
To avoid this issue, we select $\tau_{min}=1/\lambda_{max}$ to build $D_{ij}$, where $\lambda_{max}$ is the largest Laplacian eigenvalue related to the fastest diffusion mode \cite{Villegas2025,FernandezIriondo2026}. We moreover explore different values of $\tau$ in the SM, and observe that the main findings are robust with respect to this parameter.

\paragraph{Information measures.}

Once the coarse-graining procedure has been defined, we can 
use information theory measures to investigate how the information content of the macronodes' signals evolves with the scale, tuned
by $d$.

We first focus on a measure of \textit{predictability}, i.e., of how informative a node signal is about its own future.
For simplicity we consider only a temporal horizon of $t=1$, for which predictability can be measured by the time-delayed mutual information (TDMI) $I(X^i_t,X^i_{t+1})$~\cite{rosas2020}, where $X^i_t$ is the state of node $i$ at time $t$.

To quantify how the dynamics of a macronode $\alpha$ is decoupled from the microscopic evolution of the underlying variables $i$, we compute the following measure of \textit{causal decoupling}:
\begin{equation}
    \Gamma(V^\alpha) = I(V^\alpha_t, V^\alpha_{t+1}) - \max_{i \in \alpha} I(X^i_t, V^\alpha_{t+1}) \ ,
    \label{eq:causal_decoupling}
\end{equation}
where $V^\alpha_t$ is the signal of macronode $\alpha$ at time t
and the index $i$ runs over the micronodes that compose $\alpha$.
$\Gamma>0$ indicates that the macroscopic variable can predict itself better than any of the microscopic elements composing it---a signature of emergent behavior \cite{rosas2020,Mediano2025}.

Finally, we define \textit{downward causation} as the influence that a macronode exerts on one of its components that cannot be accounted for by any of its microscopic elements \cite{rosas2020,Mediano2025,flack2017}:
\begin{equation}
    \Delta(V^\alpha) =\max_{j \in \alpha} \big[ I(V^\alpha_t, X^j_{t+1}) - \max_{i \in \alpha} I(X^i_t, X^j_{t+1}) \big] \ .
    \label{eq:downward_causation}
\end{equation}
$\Delta>0$ is thus evidence for downward causation.

Our definitions of $\Gamma$ and $\Delta$ are less strict than the ones of \cite{rosas2020}, as we take the maximum over $i \in \alpha$ rather than the sum.
The motivation is that summing over all microscopic variables inflates the same contribution carried redundantly by different elements of a given macronode, as discussed in \cite{Sas2025}.
Although they do not rigorously satisfy the sufficiency criteria for emergence proposed in \cite{rosas2020}, the definitions \eqref{eq:causal_decoupling}, \eqref{eq:downward_causation} still preserve the conceptual interpretation, while maintaining a reasonable computational cost.
In the SM we provide details about the estimators used to compute these information-theoretic quantities.
Note also that, while the TDMI can always be computed for all nodes in the network at any scale, $\Gamma$ and $\Delta$ are relevant only for ``true'' macronodes, i.e. nodes arising from a merger of at least two  microscopic elements. Indeed,
macronodes that contain only one micronode (i.e., 
micronodes that are just identically copied in the coarse-graining)
give trivially $\Gamma=0$ and $\Delta=0$. These ``trivial'' macronodes are thus discarded from the distribution of $\Gamma$ and $\Delta$ in the coarse-grained network (see also SM for details).

\section{Emergence of information in neural activity}

To illustrate the proposed framework, we first apply it to experimental data: a set of recordings of neuronal spiking dynamics.
This dataset reflects the spontaneous activity of neurons grown in vitro on a fractal-like surface \cite{neuronal_data}.
The geometric constraints enhance local connectivity while obstructing long-range links, resulting in a high modularity of the activation patterns (Fig. \ref{fig:sketch_and_neuro_results}a) \cite{Ludl2020,Montala_Flaquer2022}.
The system is thus intrinsically scale-dependent.
In practice, the dataset consists of $N \times T$ data matrix with $N\sim 480-730$ neural regions (depending on the
experiment), $T \sim 20000$ time points, and binary entries---$0$ for silence and $1$ for spikes \cite{neuronal_data}.
More details about the acquisition and preprocessing of the data can be found in the SM.

As the network of structural connections between the neural regions is not known, we resort as described above to an effective connectivity
network. We build it using the spiking time tiling coefficient (STTC), a well-established measure of correlation for the analysis of neural dynamics \cite{Cutts2014}.
We then apply the coarse-graining procedure defined above, based on the Laplacian of the resulting inferred effective connectivity network. In this coarse-graining, 
we choose $f$
as the sum at each time of the activities of the underlying micronodes (the activity of macronode $\alpha$ at time
$t$ is $a_\alpha(t) = \sum_{i \in \alpha} a_i(t)$, where
$a_i(t) \in \{0,1\}$ is the activity of micronode $i$ at time $t$).

The first remarkable result emerging from our analysis is that all information theoretic measures are promoted by coarse-graining, i.e., increase when the size of the coarse-grained network decreases, as shown in Fig. \ref{fig:sketch_and_neuro_results}(c)-(e).
First, the microscopic time series show no predictability ($TDMI \sim 0$) whereas macroscopic ones become more predictable as node signals are increasingly combined together.
Moreover, causal decoupling and downward causation take positive values at all scales, indicating the emergence of a coherent, macroscopic behavior decoupled from the underlying dynamics at the microscopic scale.

To ensure that our findings are not only an effect of combining several signals, we build a null model in which we randomize 
the correspondence between nodes and time series in the original network.
In this null model, we maintain the network structure, 
and therefore the coarse-graining of the nodes takes place in the same way as in the real data: at each scale, the same macronodes
are generated by merging the same sets of micronodes in the real data and in the null model. However, each macronode inherits a time series built from a random set of micronodes' signals. 
Figure \ref{fig:sketch_and_neuro_results}(c)-(e)
shows that the information theoretic measures increase with the
coarse-graining even in this null model. 
However, their average is higher for the actual data. 
The statistical tests show in fact 
that $TDMI$ and $\Gamma$ take significantly higher values
compared to the null model at all four scales tested (Fig. \ref{fig:sketch_and_neuro_results}f-h).
The increase in $\Delta$ instead is significant only at high compression.

In the SM we show that similar patterns are consistently observed across nine other neuronal cultures of the same type, suggesting the presence of a general mechanism underlying the emergence of information due to coarse-graining. In the following, we
turn to synthetic data and controlled settings in order to investigate how information reorganizes across scales.

\section{Structure-driven coarse-graining}

\begin{figure*}[ht!]
    \centering
    \includegraphics[width=\textwidth]{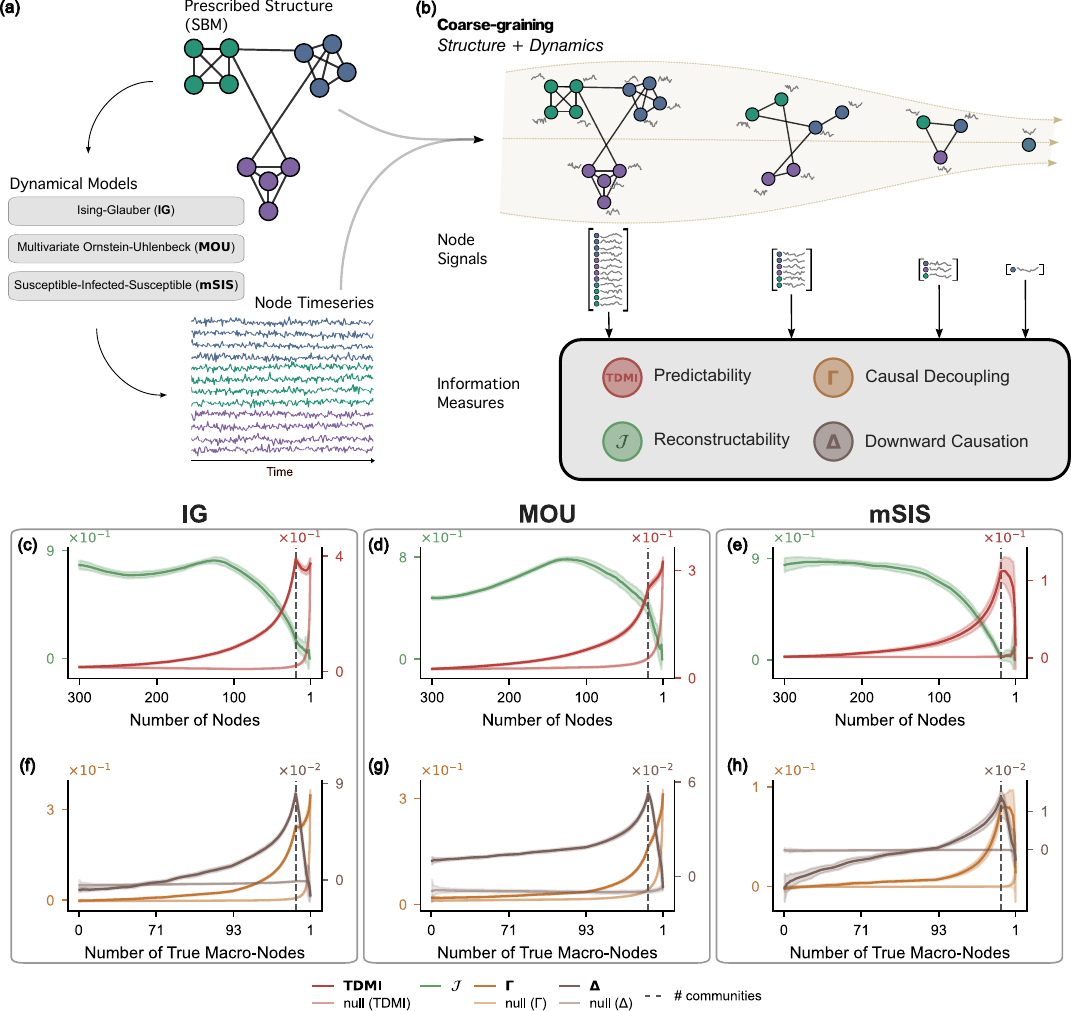}
    \caption{\textbf{Structure-driven coarse-graining.}
    \textbf{(a)} Three stochastic processes are simulated on SBM networks, providing synthetic time series data.
    \textbf{(b)} The Laplacian of the actual network informs the coarse-graining through which nodes are merged and signals are combined. Informational quantities are then extracted from the resulting time series at each scale.
    \textbf{(c-e)} Trade-off between predictability (TDMI) and  reconstruction score ($\mathcal{J}$) under coarse-graining, for three stochastic processes: Ising-Glauber (IG), Multivariate Ornstein-Uhlenbeck (MOU), and modified SIS (mSIS).
    \textbf{(f-h)} Causal decoupling ($\Gamma$) and downward causation ($\Delta$) across scales, as a function of the number of ``true" macronodes ($N_{macro}$).
    Lines correspond to mean values over the macronode population, averaged over $50$ independent realization of network and dynamics, with confidence intervals showing $\pm$ 1 standard deviation across realizations.
    The parameters of the numerical experiments are as follows.
    SBM network: $N=300$ nodes, divided in $Q=20$ communities of $15$ nodes each, with probabilities of links within and across communities given by $p_{in}=0.5,\ p_{out}=0.001$.
    Dynamical processes: $T=5000$ time steps, coupling parameter of the IG model $\gamma_1 = 1.0$, parameters of the MOU $c=a=0.5$, infection probability of the mSIS model $\beta=0.2$. The implementation of the three models is explained in the SM.
    }
    \label{fig:Results_SBM}
\end{figure*}

To address the origin of the results above, we consider networks with known structures, 
and generate controlled synthetic time series data on their nodes by simulating several stochastic processes on these networks. Since 
the structure is known, we leverage the actual structural Laplacian to inform the coarse-graining (Fig. \ref{fig:Results_SBM}a,b).

Specifically, we consider modular networks generated by a
Stochastic Block Model (SBM), comprising $Q$ equal-sized communities. This planted community structure defines an intrinsic scale, offering a testbed for the emergence of information: if communities represent functional units, we expect the macronode signals to exhibit some sort of informational signature
when the macronodes' sizes reach the community size.

We simulate three dynamical processes on each network: the Ising-Glauber (IG), the Multivariate Ornstein-Uhlenbeck (MOU), and a modified Susceptible-Infected-Susceptible (mSIS) models (see SM for details of each model), obtaining for each process and
each node a time series.
In the coarse-graining procedure, each macronode signal is
then obtained by combining the signals of its micronodes, in a way depending on the type of process. For binary time series (IG and mSIS models), merging results from a majority vote, akin to Kadanoff's spin blocks in the Ising Model \cite{Kadanoff1966,Wilson1974,Goldenfeld2018}, and a tie results in a randomly chosen value ($0$ or $1$).
Conversely, for continuous variables (MOU process) the combined signal is simply given by the average of the micronodes variables.

The presence of a ground truth network makes it possible to address the following additional questions: 
(i) how much information does the dynamics carry about the underlying structure, and (ii) how does this information depend on the
coarse-graining scale $d$?

To investigate these points, we can at each scale use the 
macronodes time series to build an effective inferred network
and measure its similarity with the actual coarse-grained
network at the same scale. In practice, for each scale $d$
we compute a symmetric correlation matrix of TDMI between 
the signals of the nodes of $G_d$,
\begin{equation}
    C_{ij} = \text{max}\{ I(X^i_t,X^j_{t+1}), I(X^j_t,X^i_{t+1}) \},\ \forall i,j \in G_d \ .
    \label{eq:tdmi_corr_matrix}
\end{equation}
This matrix can be interpreted as the adjacency matrix of a weighted
inferred network. To make the comparison with the actual
$G_d$ simpler, $C_{ij}$ is thresholded and binarized so as to have the same number of edges as in $G_d$, yielding the
unweighted, undirected inferred network $\hat{G}_d$.
We quantify the quality of this reconstruction procedure 
through the Jaccard similarity $J(G_d,\hat{G}_d)$ between the sets of edges of $G_d$ and of $\hat{G}_d$, corrected by the expected value for a random reconstruction: $\mathcal{J}(G_d,\hat{G}_d) = \text{max}\{ 0,\ J(G_d,\hat{G}_d)-J_{rand}(G_d,\hat{G}_d) \}$.
The analytical expression of $J_{rand}$ is derived in the SM.

Note that the above approach to network reconstruction is quite simplistic compared to more sophisticated and reliable techniques that exist in the literature \cite{Peixoto2019,Peixoto2025a,Peixoto2025b,Murphy2026}.
Additionally, it requires the knowledge of the true number of edges $E$, which is in general a strong assumption. The rationale
behind using this method is that our focus is not on trying to obtain the best possible reconstruction: our goal is to
investigate how the scale at which the system is observed impacts 
how much information on the system structure is encoded in the dynamic time series, using as a proxy 
the evolution of the reconstruction quality with the scale.

The results of our investigations, shown in Fig. \ref{fig:Results_SBM}(c),(d), are consistent across the three model dynamical processes considered. The impact of coarse-graining on the information content of nodes time series is similar to the one observed for the empirical data: predictability, causal decoupling, and downward causation are all enhanced by coarse-graining, with significantly higher values than in the null model.

Furthermore, the imposed community structure of the original network plays an important role. Reducing the network up to $N=Q$ macronodes (i.e. the number of original communities) yields a structure in which each macronode 
contains all and only the nodes of a given community:
as expected \cite{Villegas2025}, the coarse-graining has
effectively detected and compressed each community into a 
single macroscopic unit. 
At that level of compression, $\Delta$ shows a sharp maximum, whereas $TDMI$ and $\Gamma$ present either a cusp or a maximum, depending on the dynamics considered.
This indicates that the community-level behavior is decoupled from the underlying  microscopic dynamics and exerts influence on the corresponding micronodes.
Overall, the structural scale of the network leaves thus a clear fingerprint in the informative scale observed in the dynamics.
Communities as a whole acquire independence and individuality, a phenomenon that emerges spontaneously under coarse-graining \cite{krakauer2020, barnett2023}.

Strikingly, the reconstruction quality shows the opposite trend.
Indeed, although the chance-corrected Jaccard score reaches up to $\sim 0.85$ at the microscopic scale, it shows a decreasing
trend under coarse-graining, in opposition with predictability.
This suggests a trade-off between the two quantities, which
can be intuitively understood. Indeed, 
at the microscale a node's dynamics is driven by the one of its neighbors, so that it predicts its own dynamics rather poorly, whereas this makes the actual connections detectable from the observation of the dynamical time series.
At the macroscale this mechanism is reversed: each macronode dynamics possesses its own evolution, being more predictable yet less related to those of neighboring macronodes (making the
inference of connections between macronodes from their dynamics
more difficult). This picture however also depends on the
observation length $T$ of the node time series, as we explore in the
SM: for large $T$ values ($\sim10^4-10^5$) reconstruction becomes more robust with respect to coarse-graining and the decrease
at $N\simeq Q$ becomes much less pronounced.

In the SM, we explore the robustness of our results.
First, with respect to the type of network considered: we simulate dynamical processes taking place on real-world networks, obtaining analogous results. This indicates that the observed patterns are general and not specific to the SBM network structure considered here. 
Second, we explore how the coupling strength between nodes impacts the emergence of information. In particular,
in the IG dynamics, a very weak coupling leads to nodes
behaving almost independently from each other and the dynamics is akin to a random one, hence carrying no information at any scale.
Similarly, too strong a coupling brings the system towards a magnetized state, and the time series also become trivially uninformative at any scale.

\section{The role of modularity: coarse-graining as noise filtering}

The use of synthetic networks with a clear community
structure showed that modularity is associated with the presence of a more informative scale. How strong, however, should this community structure be to give rise to emergence, and how does this effect break down when the structure becomes weaker?

To answer these questions, we define the predictability gain $PG$ of a macronode $V^{\alpha}$ as the difference between its TDMI and the average TDMI of the micronodes composing it:
\begin{equation}
    PG(V^{\alpha}) = I(V^{\alpha}_t,V^{\alpha}_{t+1}) - \langle I(X^i_t,X^i_{t+1}) \rangle_{i \in \alpha} \ .
\end{equation}
We then denote with $PG_c,\ \Gamma_c,\ \Delta_c$ the average over macronodes of the three information quantities measured at the community scale (when the number of macronodes equals the number
of communities of the original network), and evaluate their dependence on the strength on the community structure.
Using the spectral theory of random graphs, it is possible to derive, for the MOU dynamics on SBM networks, an approximate relation between the information measures and the structural and dynamical parameters.
We sketch here the general ideas of the calculation and provide the full derivation in the SM.

According to random matrix theory, the Laplacian spectrum of an SBM network is split into three sets:
a zero eigenvalue (the global diffusion mode); $Q-1$ small ``community'' eigenvalues (the slow modes); and 
$N-Q$ large eigenvalues (the fast modes) \cite{Farkas2001, Nadakuditi2012}.
Slow and fast eigenvalues are separated by a spectral gap $\Delta_\lambda$ that is proportional to the strength of the community structure and can be estimated from the parameters of the SBM ensemble (see \cite{Nadakuditi2012} and SM):
\begin{equation}
    \Delta_\lambda \simeq n(p_{in}-p_{out}) - 2\sqrt{\langle k\rangle} \ ,
    \label{eq:spectral_gap}
\end{equation}
where $p_{in}$ and $p_{out}$ are the parameters of the SBM
(resp., the probability of existence of intra- and inter-community links), $\langle k\rangle$ is the average degree of the network and $n=N/Q$.
Equation \eqref{eq:spectral_gap} sets a threshold for the detectability of communities \cite{Nadakuditi2012}.
If $\Delta_\lambda \leq 0$, the planted communities cannot be recovered by any spectral method, even if $p_{in}>p_{out}$.
Contrarily, if $\Delta_\lambda>0$ we can approximate the Laplacian spectrum with three eigenvalues corresponding to the different modes of diffusion: $\lambda_0$, the global mode; $\lambda_s$, the slow mode with multiplicity $Q-1$; $\lambda_f$, the fast mode with multiplicity $N-Q$.

\begin{figure*}[ht!]
    \centering
    \includegraphics[width=\textwidth]{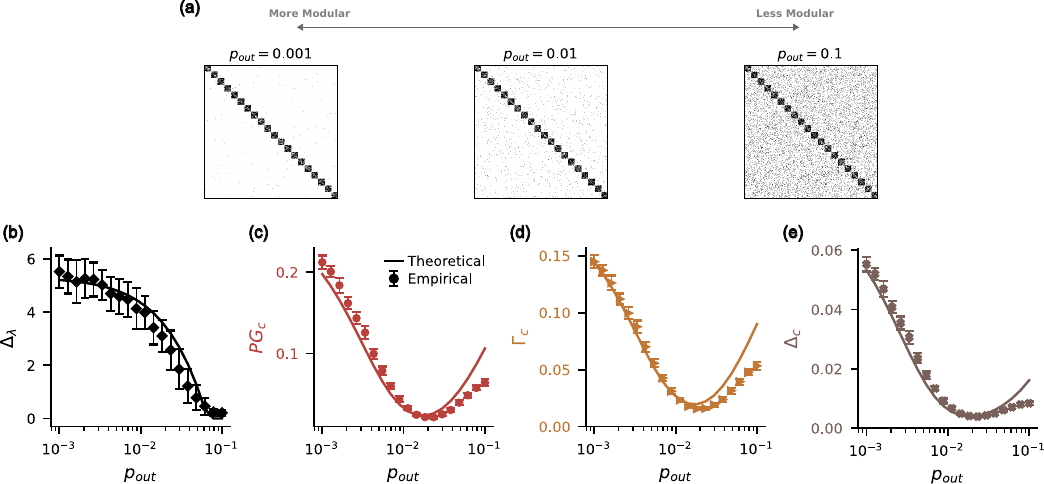}
    \caption{\textbf{The impact of modularity on the emergence of information.}
    \textbf{(a)} Adjaceny matrices at different levels of modularity ($p_{out}$).
    Theoretical and measured spectral gap \textbf{(b)}, predictability gain \textbf{(c)}, causal decoupling \textbf{(d)}, and downward causation \textbf{(e)} at the community scale for a MOU dynamics occurring on an SBM network.
    Markers and error bars correspond to average $\pm$ standard deviation over 50 realizations of network and dynamics, while solid lines correspond to theoretical predictions.
    The parameters of the numerical simulations are: $N=300,\ Q=20,\ p_{in}=0.8,\ a=c=0.5,\ T=5000$ time steps.
    }
    \label{fig:modularity_diagram}
\end{figure*}

In Gaussian processes such as the MOU, entropies (and hence mutual information) depend only on the covariances between variables, that can be expressed in terms of the spectral structure of $L$ by projecting the dynamics onto the Laplacian eigenbasis.
Consequently, we can leverage this three-rates approximation to relate $PG_c,\ \Gamma_c,\ \Delta_c$ to the parameters of the SBM ensemble and of the MOU dynamics.

The calculations show that, within this approximation, at the community scale $PG_c$ is positive because the macroscopic TDMI does not depend on $\lambda_f$.
On the contrary, at the microscopic level all modes are relevant, and the TDMI takes lower values due to the contribution of fast modes.
This argument clarifies the role of coarse-graining: it filters out the noisy modes of the dynamics, while leaving the slow and more predictable ones untouched.
Additionally, the calculations yield predictions for $\Delta_{\lambda},\ PG_c,\ \Gamma_c,\ \Delta_c$ that are in agreement with numerical simulations (Fig. \ref{fig:modularity_diagram}).
As expected, all quantities  decrease as the community structure becomes less strong (i.e. as $p_{out}$ increases, at fixed $p_{in}$).

Beyond $p_{out}\simeq 0.02$, an upturn is observed in the information metrics, which the theory reproduces: once the community modes become fast, the global mode of the dynamics becomes more relevant to the macroscopic signals.
As $\Delta_\lambda$ decreases towards zero (around $p_{out}\simeq 0.06$, still well below $p_{in}$), the three-rates approximation breaks down, and theoretical predictions and numerical simulations diverge.

\section{Dynamics-driven coarse-graining}

\begin{figure*}[t!]
    \centering
    \includegraphics[width=\textwidth]{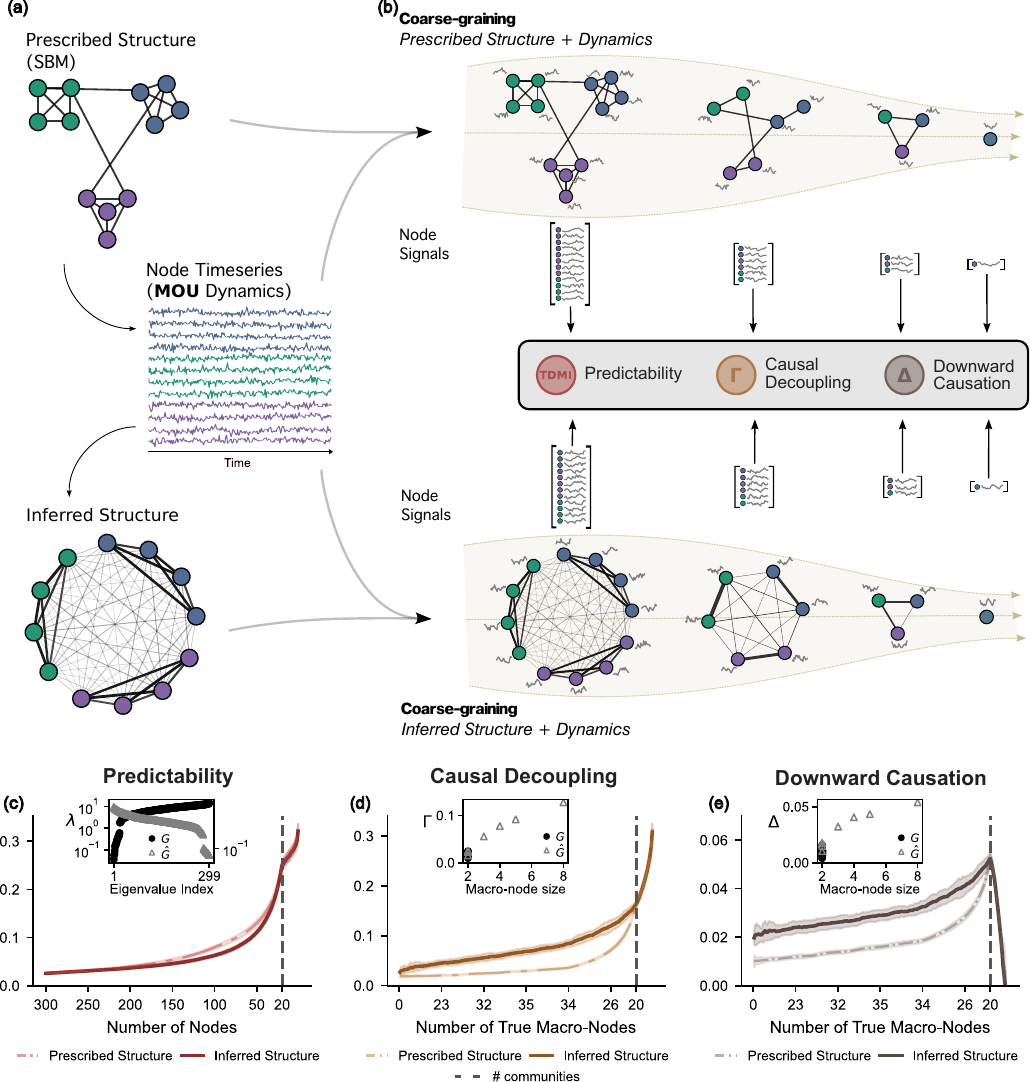}
    \caption{\textbf{Evolution of information under dynamics-driven coarse-graining.}
    \textbf{(a-b)} Two ways of performing the coarse-graining, either using the true (prescribed) Laplacian or the one reconstructed from dynamics.
    \textbf{(c)} Predictability as a function of the coarse-graining. The inset shows the spectra of the Laplacians corresponding to the original ($G$) and reconstructed ($\hat{G}$) network.
    \textbf{(d)} Evolution of causal decoupling and \textbf{(e)} downward causation across scales, with insets displaying the correlation between $\Gamma$ (or $\Delta$) and macronode size at the scale such that 20 mergers of micronodes have occurred, for structure-driven ($G$) and dynamics-driven ($\hat{G}$) coarse-graining. In \textbf{(c-e)}, the vertical
    dashed lines correspond to the scale at which the number of macronodes equals the number of communities $Q$ in the original network. 
    Curves represents the mean values of the distributions, averaged over 20 independent realizations of a MOU dynamics taking place on SBM networks, with shaded areas spanning 1 standard deviation across realizations.
    The insets refer instead to a single realization.
    Parameters are as in Fig.\ref{fig:Results_SBM}.
    }
    \label{fig:DDR_MOU_SBM}
\end{figure*}

In the previous sections, we have applied the coarse-graining
procedure in two ways: first, starting from data of neural activity on an unknown network, thus using a network structure inferred from the dynamics, and second on synthetic cases where knowledge of the network
made it possible to use the actual Laplacian. Here, we relate the
results obtained in these two cases by comparing the structure-driven (SDC) and the dynamics-driven (DDC) coarse-graining.

To this aim, we consider the synthetic time series analyzed above
(where the actual network is known) and treat them as though the
network were not known: we use the dynamical signals to build an inferred network $\hat{G}$ between the nodes, and perform a coarse-graining based on the Laplacian of this reconstructed network.
In practice, we interpret the full correlation matrix \eqref{eq:tdmi_corr_matrix} as the adjacency matrix of $\hat{G}$, that is thus a complete and weighted graph (Fig. \ref{fig:DDR_MOU_SBM}a). We do not need to threshold
and binarize, since the issue here is not to measure the quality of the reconstruction.

We compare the evolution across scales of the information 
theoretic quantities obtained by performing a coarse-graining either
based on the Laplacian of $G$ (SDC) or of $\hat{G}$ (DDC) in Fig.
\ref{fig:DDR_MOU_SBM}(c)-(e). 
Predictability displays the same behavior for SDC and DDC, which
can be related to the fact that $\hat{G}$ presents a spectral gap similar to the one of $G$ (see inset).
Because of this feature, both approaches recover the planted community structure, combining all nodes belonging to the same community into a single macronode when the number of macronodes
reaches the number of communities.
This supports our initial hypothesis that microscopic scale reconstruction errors may be absorbed by coarse-graining and become negligible at coarser scales.

On the other hand, causal decoupling and downward causation are promoted by DDC even for low $d$, i.e., the early micronode merging events, 
in a much stronger way than in the structure-driven case (Fig. \ref{fig:DDR_MOU_SBM}d-e). This apparently surprising 
result can in fact be explained by a detailed investigation 
of the sequence of node mergers. Indeed, as illustrated in the insets of Fig. \ref{fig:DDR_MOU_SBM}d-e and in the hierarchical clustering dendrograms of $G$ and $\hat{G}$ in the SM, 
the first merging events (at small $d$) involve typically
pairs of micronodes for $G$ (SDC case), 
producing many macronodes of size two.
Conversely, the coarse-graining of $\hat{G}$ (DDC case) creates fewer but larger macronodes. 
Due to their larger sizes, the macronodes of the coarse-grained
$\hat{G}$ tend thus to contain more information than the ones
of the coarse-grained $G$ (at given number of merging events).

The analytical tractability of the MOU dynamics provides
further insights into the nature of the DDC.
For Gaussian systems, the inferred network 
we defined is a function of the covariance matrix at temporal lag $h=1$, denoted by $\Sigma(h=1)$.
In the SM we show that $\Sigma(h)$ can be written as the average of the network propagator $K(\tau)$ over diffusion times $\tau = c \times (h+s)$, where $s$ follows an exponential distribution $P(s) = ae^{-as}$:
\begin{equation}
    \Sigma(h) = \frac{\sigma^2}{2a}e^{-ah}\mathbb{E}_{s\sim \text{Exp}(a)}\big[K(c(h+s)) \big] \ ,
\end{equation}
where, $c,\ a,\ \sigma$ are respectively the coupling strength, the inverse memory term, and the noise amplitude of the MOU process (see SM).
For the slow modes, which carry the community structure,
\begin{equation}
    \Sigma(h) \simeq \frac{\sigma^2}{2a}e^{-ah}K(\tau_{eff})
\end{equation}
with an effective diffusion time $\tau_{eff}=c(h+1/a).$
More precisely, the Laplacian mode $\lambda_k$ is propagated over a time $\tau_k = ch + \ln(1+c\lambda_k/a)/\lambda_k$, which decreases from $\tau_{eff}$ for the slowest modes towards $ch$ for the fastest ones.
This highlights a connection between coarse-graining and inference from dynamics: the DDC acts like an SDC defined at a shifted diffusion time given by $\tau_{eff}$.
For the parameters used throughout the paper we have $\tau_{eff}=1.5$ and $\tau_{min} = 1/\lambda_{max} \leq 1/\lambda_f=0.128$, which guarantees $\tau_{eff}>\tau_{min}$.
At fixed $h$, the inequality holds whenever the dynamical diffusion---which is enhanced by the coupling strength and by the memory---is faster than the fastest intrinsic diffusion mode of the network.
Thus, reconstruction from temporal correlations can be seen as a form of coarse-graining because the dynamics used for inference diffuses over the network, modulated by the intrinsic memory of the system $1/a$.
This also reconciles the early emergence of positive values of $\Gamma$ and $\Delta$ observed in both a DDC with $\tau=\tau_{min}$ (Fig. \ref{fig:DDR_MOU_SBM}) and in an SDC with $\tau \gg \tau_{min}$ (see SM).

Although our analytical results concern only the MOU dynamics, the intuition behind remains relevant for practical uses where the actual interaction network is unknown:
a coarse-graining based only on time series data might never be able to resolve the finest scales of a system, as they get blurred by the evolution of the dynamics.

\section{Discussion}

In this work, we have proposed a general framework to explore the emergence of informative scales in modular systems.
Specifically, we have put forward a systematic pipeline
combining coarse-graining techniques for networked systems with an information-theoretic perspective, allowing to probe how the informative content of multivariate signals 
evolves along the scale at which the system is coarse-grained.
The coarse-graining procedure is informed by the network Laplacian, which determines which nodes are merged together at each scale.
Importantly, each resulting macronode inherits a time series
built from the time series of the nodes composing it. 
The application of information theory tools to these macro
time series makes it possible to detect signatures of predictability, causal decoupling, and downward causation across scales \cite{rosas2020,Mediano2025,flack2017}.
Crucially, this approach can also be applied to cases where the actual graph structure is not known by creating an effective network of interactions from the microscopic time series and 
leveraging its Laplacian. We argue that, even if the inference is noisy, microscopic errors may be counterbalanced by coarse-graining, a hypothesis that is supported by our numerical experiments.
Not knowing the network has a price, however: for Gaussian dynamics, inferring it from pairwise temporal correlations is itself a coarse-graining, at an effective diffusion time set by coupling and memory, which blurs the finest scales before any explicit coarse-graining is applied.

The application of our framework to empirical data from
neural dynamics and to synthetic data obtained from numerical simulations of several processes revealed that a well-posed coarse-graining significantly increases the information encoded in time series data.
Macroscopic signals are indeed more predictable compared to the fundamental scale, and show signatures both of causal decoupling and downward causation.
However, coarse-graining also presents some drawbacks.
The inference of the network structure from dynamics is hindered when the system is too compressed, highlighting a scale-dependent trade-off between predictability and reconstructability at fixed observation length.

Interestingly, a similar trade-off result was recently observed by Murphy \textit{et al.} \cite{Murphy2024}. Yet, there are important differences between our setting and that of \cite{Murphy2024}.
First, in the study of Murphy \textit{et al.}, predictability and reconstructability are ensemble-averaged quantities, whereas in our case TDMI and $\mathcal{J}$ are measured for a specific instance of network and dynamics.
Second, for Murphy \textit{et al.}, predictability is defined as the information about the dynamics that can be accessed from the structure, while our notion of predictability denotes the information that the dynamics carries about its own future.
Third, the duality stated in \cite{Murphy2024} emerges when varying the temporal observation length $T$, whereas in our framework the trade-off unfolds along the scale of the coarse-graining at fixed $T$. 
Additional analyses inspired by this point show in the SM that in our setting the mean values of $TDMI,\ \Gamma,\ \Delta$ are stable at any resolution scale for $T\gtrsim500$.
On the other hand, reconstruction at coarser scales improves with time series length, indicating that the trade-off we observed is not fundamental but parametrized by $T$.

It is also interesting to put our results in perspective with
respect to previous studies on the effect of coarse-graining on multivariate time series data.
For instance, Meshulam \textit{et al.} proposed a phenomenological renormalization 
to inspect the activity of neuronal networks across scales \cite{Meshulam2019}.
To compare this method with ours, we conducted numerical experiments using the phenomenological renormalization in place of the Laplacian-based coarse-graining but found that the former is unable to consistently detect emergent information or specific scales (see SM).
This is likely due to an intrinsic limitation of the approach of \cite{Meshulam2019}---the fact that variables are iteratively merged by pairs---which is instead absent in the Laplacian-based coarse-graining approach we use.

Other recent work studied data of neuronal and brain activity across scales, focusing however on specific resolutions \cite{FernandezIriondo2026,Rajpal2026}.
Conversely, we scan all possible scales by employing a coarse-graining with a continuous parameter, which enables the spontaneous emergence of informative macroscales.
In this light, our joint theoretical and experimental results on data and network models help build a common ground for the aforementioned studies.

Finally, and given the increasing importance attributed to group interactions in the study of complex systems \cite{battiston2020, Bick2023, Iacopini2019, Skardal2020, Schawe2022, robiglio2025b}, we also extend our pipeline to higher-order networks:
we consider in the SM an Ising-Glauber dynamics on modular systems with three-body couplings. Strikingly, we find
the same informational landscape observed for pairwise networks:
predictability, causal decoupling and downward causation increase with compression, providing signatures of the intrinsic scale defined by the communities.
The reconstruction score shows also a similar behavior as
in the pairwise networks: 
leveraging the correspondence between group interactions and synergistic behavior \cite{robiglio2025a} makes it  
possible to correctly infer a large percentage of both pairwise and three-body connections at the microscopic scale, whereas the reconstruction score decreases along coarse-graining.
In particular, we observe that macronode triplets supporting a higher-order interaction lose their synergistic signature at coarser scales, and their synergy-redundancy balance becomes equal to the one of random triplets (i.e. composed of three nodes chosen at random, see SM), hindering their detection.

This result is in apparent contrast with the statement of Thibeault \textit{et al.} according to which dimensionality reduction should promote the emergence of group interactions \cite{Thibeault2024}.
However, this contrast stems from the different framing of the issue, as 
the concept of dimensionality reduction can be implemented in different ways.
The approach of \cite{Thibeault2024} is theoretical---they derive reduced equations of a given network dynamics---while ours is rather observational---we combine node time series according to a coarse-graining scheme and measure their informative content.
Furthermore, the fact that coarse-grained signals do not display synergy may not be sufficient to rule out the presence of group interactions, as there is no direct correspondence between higher-order mechanism and behavior \cite{Rosas2022,robiglio2025a,Caprioglio2026}.

\section{Limitations and outlook}

It is worth highlighting some limitations or subtle points of our framework, especially as they might provide inspiration for future work. 
A first delicate step, when the available data is limited to 
the nodes signals time series, concerns the inference of an
effective network between the nodes. 
The choice of the inference method is generally dependent on the context and application, and should be made carefully. We have limited here our investigations to 
one inference method in each studied case, both based
on correlations (respectively, 
to analyze the neuronal data on the one hand, and to 
investigate the reconstruction quality as a function of scale on the other hand).
Future work could test whether different reconstruction methods yield similar outcomes in terms of emergent information---a matter that is especially relevant when dealing with noisy empirical data.

Another facet that remains to be explored is the role of the temporal resolution.
For simplicity, we have considered a horizon of one time step in the computation of TDMI.
Nevertheless, the study of long-time correlations in systems displaying memory effects is a natural extension of this work.
Moreover, our coarse-graining scheme involved only the number of variables; it would also be possible to compress signals along the temporal axis, thus reducing the number of time points.
A joint spatial-temporal coarse-graining may uncover further properties of multivariate systems, for example in those cases where there is a clear separation of temporal scales.

Despite these limitations, our work, and in particular our results
that the information extracted from time series data is scale-dependent, opens several perspectives in complex systems science. 
A first one is in the topic of network inference, in which an open question concerns the intrinsic limitations in reconstructing a network from the dynamics it supports \cite{Peixoto2025b,Murphy2026,Aguilar2026}. Assessing how the resolution scale affects such limitations is thus an interesting 
avenue for future research.
A second topic concerned by our findings is the one of higher-order interactions. 
Indeed, the informational fingerprint of a system generally depends on the scale at which it is probed \cite{Varley2022}, so that even higher-order effects are expected to be scale-dependent features.
This poses a challenge to their detection in practical situations, especially in those cases where the available data correspond to a coarser scale compared to the one at which the fundamental dynamics evolves.
Further work should explore systematically how different resolutions may affect the detection and estimation of higher-order interactions.
This includes both the network science perspective, where group mechanisms are modeled through hypergraphs or simplicial complexes, and the information-theoretic standpoint, for which higher-order effects refer to patterns observed in multivariate data \cite{Rosas2022}.

Finally, the ideas we presented here can be further applied to the study of large populations of neurons.
Evidence indicates that computation in such systems can be effectively described by a small number of latent variables, which are, to a considerable extent, decoupled from the underlying microscopic activity \cite{Mastrogiuseppe2018,Cunningham2014,Dinc2026}.
This notion is closely related to the information-theoretic definition of emergence, although it can be realized in several distinct ways.
Low-dimensional latent variables are usually defined by variance explained \cite{Ahrens2012,Kobak2016,Gallego2017} or by an inferred reduced dynamics \cite{Yu2005,Yu2009,Petreska2011,Pandarinath2018}, but rarely by the information they carry about the system's evolution or its symmetries \cite{Guadagnuolo2026,rosas2025}.
Our approach based on coarse-graining and information theory offers a complementary perspective by identifying effective macroscopic variables through their information content.
Overall, these different notions of ``macroscopic'' are usually studied separately, which raises several intriguing questions:
How do the principal directions of variability in the data, the latent variables driving the dynamics, and the macroscopic signals obtained through coarse-graining relate to one another?
Are the latent variables also the most informative macroscopic descriptors?
Do they exhibit emergent behavior in the information-theoretic sense?
Answering these questions would substantially advance our understanding of distributed computation in large populations of neurons.

\section*{Data Availability}
The code used to produce the results is available in Ref. \cite{code_repo}, and the data of neural activity can be found in \cite{neuronal_data}.

\section*{Acknowledgments}
The authors acknowledge support by the ``BeyondTheEdge: Higher-Order Networks and Dynamics'' project (European Union, REA Grant Agreement No. 101120085).
G.P. acknowledges support from the European Research Council (ERC) Consolidator Grant under the European Union's Horizon Europe programme (grant agreement No. 101171380, project RUNES).
C.A. thanks J. Soriano, M. Olives-Verger, and A. Santoro for their help in finding and analyzing the data of neuronal activity.

\section*{Author Contributions}
C.A., A.B., and G.P. designed the study. C.A. and B.P. developed the code and performed the numerical simulations. C.A. performed the analytical calculations, and analyzed the neural data. B.P. prepared the main-text figures and contributed to the analysis of the results. A.B. and G.P. supervised the project. All authors discussed and interpreted the results and contributed to writing the manuscript.

\section*{AI statement}
The authors employed Claude AI by Anthropic to perform the analytical computations supporting Section V and VI, and presented in the SM.
It was also used to review and produce part of the code used for numerical experiments and for analyzing the data of neural dynamics.
All outputs were rigorously checked and fixed by the authors, who take full responsibility for all parts of this manuscript.

\bibliographystyle{apsrev4-2}
\bibliography{refs_main}

\end{document}


\title{Supplemental Material: The information content of network dynamics across scales}

\author{Cosimo Agostinelli}
\affiliation{Aix-Marseille Univ, Université de Toulon, CNRS, CPT,
Turing Center for Living Systems, 13009 Marseille, France}
\author{Bernardo Pereira}
\affiliation{Dipartimento di Scienze Matematiche, Politecnico di Torino, Turin, Italy}
\author{Alain Barrat}
\affiliation{Aix-Marseille Univ, Université de Toulon, CNRS, CPT,
Turing Center for Living Systems, 13009 Marseille, France}
\author{Giovanni Petri}
\affiliation{NPLab, Network Science Institute, Northeastern University London, London, UK}

\renewcommand*{\citenumfont}[1]{S#1}
\renewcommand*{\bibnumfmt}[1]{[S#1]}

\setcounter{figure}{0}
\setcounter{table}{0}
\setcounter{equation}{0}
\setcounter{page}{1}
\setcounter{section}{0}

\makeatletter
\renewcommand{\thepage}{\roman{page}}
\renewcommand{\thefigure}{S\arabic{figure}}
\renewcommand{\theequation}{S\arabic{equation}}
\renewcommand{\thetable}{S\arabic{table}}

\setcounter{secnumdepth}{2}
\maketitle
\onecolumngrid

\tableofcontents
\clearpage

\section{Spiking dynamics of in vitro neuronal cultures}

\subsection{Data description}

We use experimental data from experiments described in 
\cite{Haeb2025_protocol_neurons, Montala_Flaquer2022}.
These data were produced by neuronal populations grown in vitro, whose spontaneous activity was detected via calcium imaging.
The cells were placed in a fractal-based Sierpinski substrate, whose geometry constrained the neuronal growth, leading to a topographically modulated network dynamics \cite{Ludl2020, Montala_Flaquer2022}.
Data include recordings from rat primary cortical cultures grown on surfaces of 6 mm diameter, and the developmental stage we consider is 7 days after culturing the cells in vitro (DIV 7).

Signals are recorded at the level of regions of interest (ROI) defined by a grid laid on the 6 mm diameter culture area, yielding $\sim 480-730$ ROIs depending on the culture.
Each ROI captures the fluorescence signal from a small local group of neurons, typically on the order of 5–10 neurons, although this number may vary across ROIs.
Neuronal activity is recorded via calcium fluorescence imaging and translated into binary time series with a temporal resolution of 30ms.

The data are openly available at \cite{neuronal_data} and more information about the experimental setup and the data collection can be found in \cite{Haeb2025_protocol_neurons, Montala_Flaquer2022}.

\subsection{Data preprocessing}

By measuring correlations between pairs of ROIs it is possible to build an effective connectivity (EC) network.
In general, this is a weighted graph where the strength of connections between node pairs (i.e. edge weights) are given by the correlation between the associated time series.
We estimate such correlations via the Spike Time Tiling Coefficient (STTC) \cite{Cutts2014}.
This coefficient is symmetric by construction, and we take as edge weights the absolute value of the measured STTC.
This is necessary in order to apply a Laplacian-based coarse-graining, which would otherwise suffer from interpretation and implementation problems due to edges with negative weights.
We do not perform any thresholding nor binarization on the EC, so that the resulting structure is a complete, weighted, and undirected network with non-negative link weights.

\subsection{Results for all batches of neuronal cultures}

\begin{figure}[ht!]
    \centering
    \includegraphics[width=\textwidth]{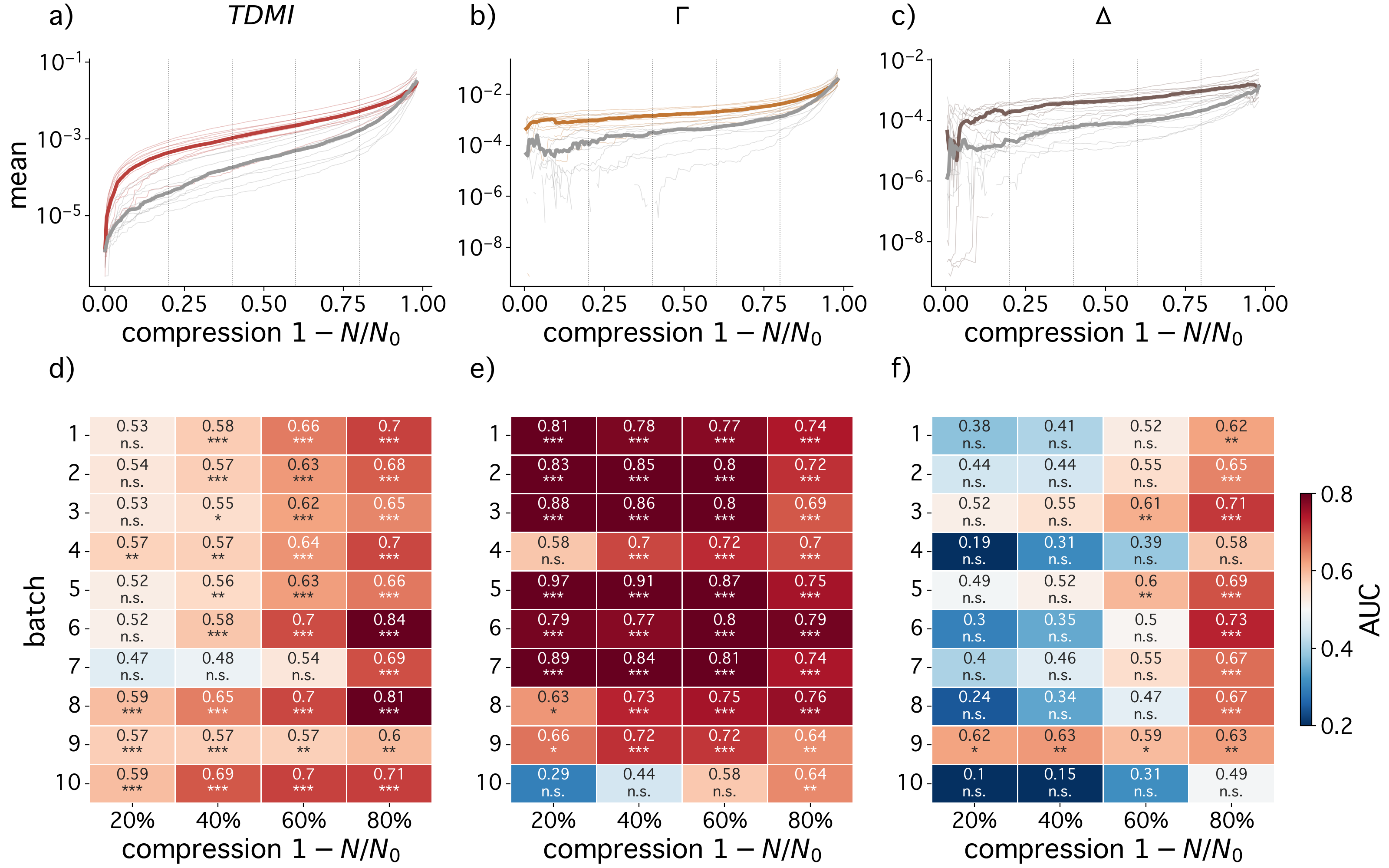}
    \caption{Top: mean across (macro)nodes for results (colored) and null (gray) for each batch (thin lines) and median across batches (thick line); points with zero mean are omitted. Dotted vertical lines indicate the values of the compression factor
    at which we perform statistical testing.
    Bottom: AUC = P(data $>$ null) from one-sided Mann-Whitney tests at $20,40,60,80\%$ of compression; stars: Holm-corrected p-values, with the 12 tests of each batch (4 positions $\times$ 3 measures) as one family; $^*p<0.05$, $^{**}p<0.01$, $^{***}p<0.001$, n.s. = not significant.}
    \label{fig:neuro_all_batches}
\end{figure}

We present the results for the 10 neuronal cultures available from the dataset \cite{neuronal_data}.
Figure \ref{fig:neuro_all_batches} shows that the behavior of $TDMI,\ \Gamma,\ \Delta$ under coarse graining is consistent across batches.
The x-axis is here given by the compression factor $1-N/N_0$ ($N_0$ being the initial number of nodes) to allow comparisons across cultures of different sizes.
In fig. \ref{fig:neuro_all_batches}d-f we report the statistical tests for the three measures at four selected levels of compression.
Predictability starts being consistently higher than the one
obtained for the null model at compression $\sim40\%$, whereas values of causal decoupling are highly significant ($p<0.001$) for almost all batches at any compression considered.
The increase in downward causation instead departs from the null model only at higher compression ($\sim80\%$).

\clearpage

\section{Stochastic processes on networks}

\subsection{Ising-Glauber dynamics}

In the Ising model each node represents a spin in a magnetic material and can take one of two values $\{-1,1\}$. 
According to the Glauber dynamics, the transition probability for a node $i$ to change state in the next time step is given by
\begin{equation}
    P\big(s_i(t)=s \rightarrow s_i(t+1)=-s\big) = (1 + e^{\beta \Delta E(s_i(t))})^{-1} \ ,
    \label{eq:IG_prob}
\end{equation}
where $\beta$ is the inverse temperature and $\Delta E(s_i)$ is the variation of energy induced by the spin flip $s_i \rightarrow -s_i$.
$\Delta E(s_i)$ is given by the Hamiltonian of the Ising model without external magnetic field: $H = -J_1 \sum_{i,j} A_{ij} s_i s_j$, where $A_{ij}$ is the adjacency matrix that specifies which spins are connected.
We can set $\beta=1$ without loss of generality and introduce the rescaled coupling parameter $\gamma_1 = J_1 \langle k_1 \rangle$, 
where $\langle k_1 \rangle$ is the average node degree in the network.
$\gamma_1$ controls the tendency of neighboring nodes to align their spins, thus determining the level of global magnetization of the system.

The transition rule \eqref{eq:IG_prob} can be used to simulate the dynamical evolution of a spin system in discrete time steps.
Specifically, we consider a synchronous update of the spins: at each time point $t$ we evaluate which spins will change state at time $t+1$ according to \eqref{eq:IG_prob}; afterwards, all those spins are flipped simultaneously.
The resulting process is Markovian, and yields binary time series corresponding to the state of nodes at every time point.

A standard way to include higher-order interactions in this model is by adding a term to the Hamiltonian that accounts for the three-body coupling \cite{Contucci2024, robiglio2025b}:
\begin{equation}
    H = -\frac{\gamma_1}{\langle k_1 \rangle} \sum_{i,j} A_{ij} s_i s_j -\frac{\gamma_2}{\langle k_2 \rangle} \sum_{i,j,k} B_{ijk} s_i s_j s_k \ . 
    \label{eq:hamiltonian_IG}
\end{equation}
$B$ is the binary tensor whose entry $B_{i,j,k}=1$ if there exist a group interaction among $i,\ j,\ k$, and $B_{i,j,k}=0$ otherwise.
The dynamics still evolve according to the Glauber rule \eqref{eq:IG_prob}.

\subsection{Multivariate Ornstein-Uhlenbeck process}

We consider the following Multivariate Ornstein-Uhlenbeck (MOU) process as a stochastic dynamics taking place on top of a network \cite{gilson2020}:
\begin{equation}
    d\textbf{x} = - (aI + cL)\textbf{x}dt + \sigma dW \ .
    \label{eq:MOU_process}
\end{equation}
Here, $\textbf{x}$ is the vector of nodes' variables, $a$ is the decay rate of the process, $c$ is the coupling strength between nodes, $I$ is the identity matrix, $L$ is the network Laplacian, $\sigma$ is the noise amplitude, and $W$ is white noise with zero mean and variance 1.
In our simulations we set $c=a=0.5, \ \sigma=1$, and in all theoretical calculations we assume $c>0$.
This process can be simulated in discrete time steps, yielding time series that are normally distributed as the process is Gaussian.

\subsection{Modified SIS model}

The third stochastic process we employ is a modified version of the Susceptible-Infected-Susceptible (SIS) model of epidemic spreading
in discrete time.
In this two-state dynamics nodes can be either susceptible (S) or infected (I) and the latter can infect healthy neighboring nodes with a fixed probability $\beta$.
At each time step, the probability for a healthy node $i$ to be infected at the next time step is therefore:
\begin{equation}
    P_i\big( S\rightarrow I \big) = 1 - (1-\beta)^{\mathcal{I}_i(t)} \ ,
\end{equation}
where $\mathcal{I}_i(t)$ is the number of infected neighbors of $i$ at time $t$.
In the standard SIS formulation, infected nodes recover at constant rate $\mu$ and independently of the neighbors' state.
However, this mechanism does not match our framework.
The coarse-graining scheme we employ is based on the network Laplacian and assumes the dynamics to be fully encoded in $L$. 
A spontaneous recovery would break this correspondence by partially decoupling structure and dynamics, thus undermining the relevance of a Laplacian-based coarse-graining.

For this reason we choose a recovery rate equal to the probability of not getting re-infected by infected neighbors:
\begin{equation}
    P_i\big( I\rightarrow S \big) = 1 - P_i\big( S\rightarrow I \big) \ .
\end{equation}
In this way the state of a node at every time is (statistically) determined by the one of its neighbors at the previous time step, akin to Ising-Glauber dynamics.
Apart from the fraction of initially infected nodes, that in our simulation we set to $30\%$, $\beta$ is the only parameter of this model.

\clearpage

\section{Computation of information-theoretic quantities}

All observables we consider are based on mutual information, which can be expressed as a combination of Shannon entropies:
\begin{equation}
    I(X,Y) = H(X) + H(Y) - H(X,Y) \ .
\end{equation}
The computation of predictability, causal decoupling, and downward causation therefore reduces to the estimation of entropies.

This is not a problem when dealing with simulated stochastic processes.
In the IG and mSIS models the variables are binary at any scale and the plug-in estimator (also called maximum likelihood estimator) corresponding to the definition of entropy is sufficient:
\begin{equation}
    H_b(X) = - \sum_{x \in \{-1,1\}} p(x) \log p(x) \ .
\end{equation}
This is because the probability distribution $p(x)$ can be well estimated from the observed time series, as it is easy to simulate a number of time steps much greater than the number of possible states.
The same reasoning applies also to the joint entropy $H_b(X,Y)$.

The MOU process entails instead Gaussian variables, whose entropy can be expressed in terms of their variance $\sigma$, that is directly estimated from the data:
\begin{equation}
    H_g(X) = \frac{1}{2} \log (2 \pi e \sigma^2) \ .
    \label{eq:entropy_gauss}
\end{equation}
Eq. \eqref{eq:entropy_gauss} can be generalized to a multivariate normal distribution to compute the joint entropy:
\begin{equation}
    H_{g}(X,Y) = \frac{1}{2} \log \big( (2 \pi e)^2 |\Sigma_{XY}| \big) \ ,
\end{equation}
where $|\Sigma_{XY}|$ is the determinant of the covariance matrix.
It follows that the mutual information can be expressed via the correlation coefficient $\rho$ as
\begin{equation}
    I_g(X,Y) = -\frac{1}{2} \log(1-\rho^2) \ .
\end{equation}

Computing entropies for the data of neural spiking dynamics is a more delicate matter.
Although variables are initially binary---0 for silence or 1 for spikes---the coarse-graining enlarges the set of possible values they can take because macroscopic signals are produced by summing the activity of the underlying ROIs.
A macronode composed by $m$ nodes can thus take values in the range $[0,m]$.
As a consequence, the naive plug-in estimator may be biased due to undersampling of all possible configurations of $p(x)$ \cite{Paninski2003} and more precise estimators are needed.

In cases where the undersampling is not expected to have major consequences, i.e. when the average configuration occupancy is $\geq 5$, we employ the Miller-Madow estimator, which includes a first-order correction to the maximum-likelihood estimator \cite{DeGregorio2024}.
In undersampled regimes, i.e. mean bin occupancy $<5$, a convenient choice is instead the Grassberger estimator, that provides bias-corrected entropies through count-based corrections when $p(x_i) \ll 1$ \cite{Grassberger2008,DeGregorio2024}.

Independently of the estimator used, all information theoretic quantities are measured in bits, i.e. using logarithms in base 2.

\clearpage

\section{Jaccard similarity for randomized graphs}

The goal is to find the expected similarity between the data-generating network $G$ and a randomly reconstructed version $\hat{G}$.
Since we require $G$ and $\hat{G}$ to have the same number of edges $E$, $\hat{G}$ is equivalent to a randomization of $G$ where edges are shuffled among nodes.
Thus, the expected Jaccard index quantifying the similarity between $G$ and $\hat{G}$ can be computed as follows.

Let us define the maximum possible number of edges $E_m = N(N-1)/2$ and denote with $S$ the number of true positive, i.e., number of links present in both $G$ and $\hat{G}$.
We can label the edges in $G$ as $e=1,2,...,E$, so that the binary vector representing the edge sequence is of the form $v = (1,1,1,...,0,0,0)$, where the first $E$ entries are ones and represent the existence of the edges $e=1,...,E$ and the last $E_m - E$ entries are zeros.
When building $\hat{G}$ with $N$ and $E$ fixed, we are sampling a reshuffled version of $v$, denoted by $\hat{v}$.
Since the reshuffling of $v$ is random, the probability distribution $P(S)$ can be computed as the number of configurations of $\hat{v}$ giving $S=s$, divided by the total number of possible configurations.
The latter is given by $\binom{E_m}{E}$.
The number of configurations with $S=s$ can be factorized as the product between the number of configurations with $s$ ones in the first $E$ entries of $\hat{v}$, times the number of configurations with $E-s$ in the remaining $E_m-E$ entries.
Altogether, this gives the hypergeometric distribution
\begin{equation}
    P(S=s) = \frac{\binom{E}{s} \binom{E_m-E}{E-s}} {\binom{E_m}{E}} \ .
\end{equation}
In our case, the Jaccard similarity between the sets of edges of $G$ and $\hat{G}$ is $J(S) = S / (2E-S)$, whose expected value is given by
\begin{equation}
    \mathbb{E}[J(S)] = \sum_{s=0}^E\frac{s}{2E-s}\ P(S=s) \ .
\end{equation}

\clearpage

\section{Empirical networks}

In the main text we applied our framework to network models and synthetic time series data.
This made it possible to control for network modularity and provided insights into the interplay between structure and dynamics across scales.
However, real networks have typically much more complex structures than the SBM employed in the main text.
Here, we assess the robustness our findings by considering empirical networks derived from real-world data.
We consider six publicly available datasets and process them in order to obtain unweighted and undirected networks.

\subsection{Data description}

The Spanish School network represents friendship relationships between students in a high-school in Spain \cite{RuizGarcia2023Triadic}.
In the original data, each student was asked to assign a value to the others from \{-2,-1,0,1,2\} (meaning very bad, bad, non-existent, good, and very good) depending on the nature of their relationship. 
In this work, we connect two nodes (students) whenever at least one of them considers having a positive relationship with the other.

The second network we employ was collected by the SocioPatterns collaboration in a high school in Marseille, France, in 2013 \cite{Mastrandrea2015, sociopatterns}.
The data contain the sequence of face-to-face contacts among students of nine classes during five days.
The interactions have a temporal resolution of 20s but for simplicity we only consider the aggregated network over the full time span, neglecting multiple interactions.

Thirdly, we study a network of coauthorships between physicists who have published on topics related to networks \cite{Newman2006}.

Two more networks come from the Copenhagen Networks Study \cite{Sapiezynski2019} and represent exchanges of calls and sms between university students over a period of four weeks.
Again, we ignore the directionality and multiplicity of interactions.

The last dataset considered represents collaborations between students while doing their homework.
The data were collected during an academic course at the Ben-Gurion University in Beer-Sheva, Israel, in 2012 \cite{Fire2012}.
The cooperation can be of three types according to the nature of the assignment (online, coding, or theoretical writing), but we disregard these details and consider all kinds of interactions as links between nodes in the network.

Network data can be found at the following links: Spanish school \cite{spanish_school_data}; French high school \cite{sociopatterns}; other networks \cite{network_repo_graphtool}.

\subsection{Results}

\begin{figure}[ht]
    \centering
    \includegraphics[width=\textwidth]{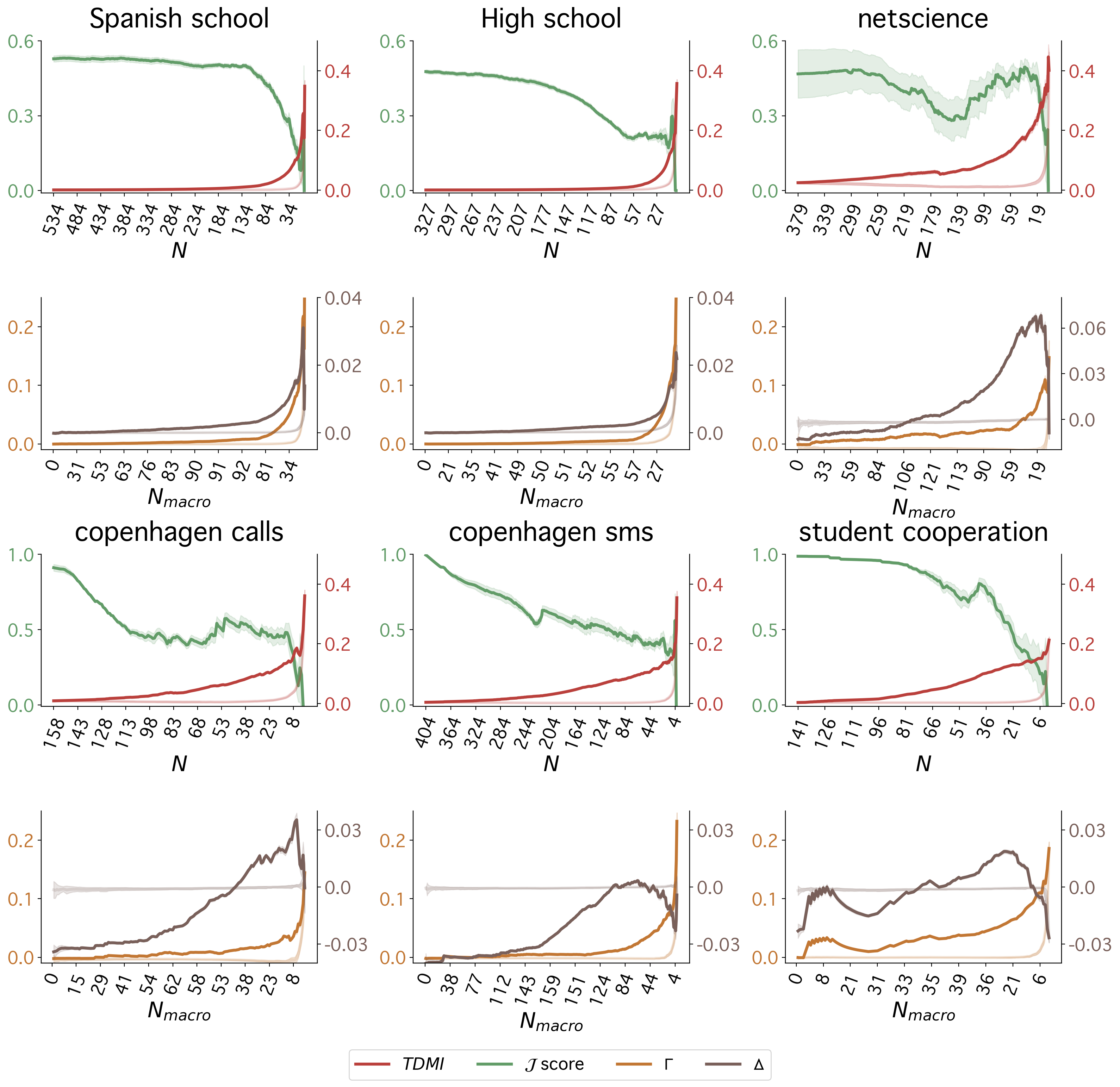}
    \caption{\textbf{Predictability, reconstructability, and emergence under coarse-graining of empirical networks.}
    The gray curves show the results for a null model where the correspondence between nodes and time series is randomized.
    Lines and shaded areas correspond to mean value $\pm$ standard deviation over 20 independent realizations of the dynamics.
    The dynamical process considered is an Ising-Glauber model with $\gamma_1=0.8$ and $T=5000$ time steps.
    }
    \label{fig:Results_realnets}
\end{figure}

The aforementioned networks serve as realistic structures to apply our framework and test the robustness of our results.
We simulate an Ising-Glauber dynamics over these structures and apply the coarse-graining scheme described in the main text.
Figure \ref{fig:Results_realnets} shows that also in this case the general trends observed for SBM networks hold true.
Initially the reconstruction score is high, while all others information metrics are null or negative.
Coarse-graining has the effect of reducing the quality of reconstruction, while fostering predictability, causal decoupling and downward causation consistently across datasets.
This indicates that the results discussed in the main text are not due to the simplistic network structure employed to run the numerical simulations.

\clearpage

\section{Impact of coupling strength on the emergence of information}

The information encoded in the temporal evolution of nodes depends on the intensity of the interactions between them.
In the limit of zero coupling, i.e. random dynamics, nodes are independent of each other and no information about the network topology can be retrieved, no matter the scale considered.
Similarly, coarse-graining unrelated signals should not increase the information they provide about their future behavior.
In the opposite limit of very strong coupling the time series become trivially uninformative as well, because the dynamics is locked and all variables have the same evolution.
For example, in the Ising-Glauber model this regime corresponds to the magnetized phase.

\begin{figure}[ht!]
    \centering
    \includegraphics[width=0.7\textwidth]{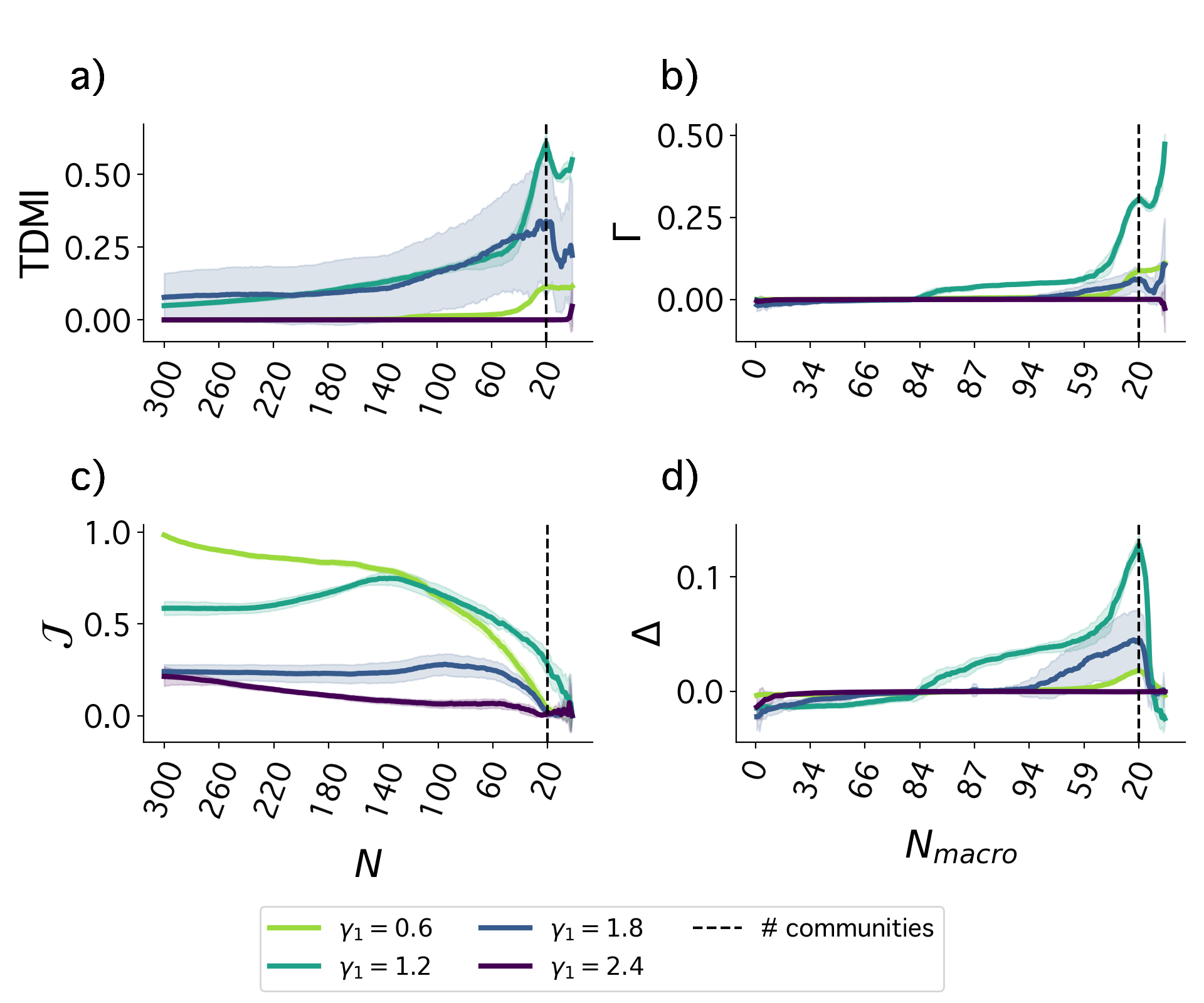}
    \caption{\textbf{Effect of coupling strength on predictability, reconstructability and emergence properties.}
    The panels show the evolution across scales of predictability \textbf{(a)}, reconstruction score \textbf{(c)}, causal decoupling \textbf{(b)}, and downward causation \textbf{(d)} for different values of the coupling parameter $\gamma_1$.
    Curves are averaged over 20 independent realizations of SBM network and IG dynamics and shaded areas cover $\pm 1$ standard deviation.
    The parameters of network and dynamics are as in fig. 2 of the main text.}
    \label{fig:IG_couplings_SBM}
\end{figure}

Figure \ref{fig:IG_couplings_SBM} confirms that the behavior of predictability, reconstructability, and emergent properties is generally non-monotonic in the coupling strength ($\gamma_1$).
The TDMI at coarser scales is first promoted by a stronger coupling ($\gamma_1=1.2$), but then decreases when interactions become too strong ($\gamma_1=2.4$).
While causal decoupling and downward causation present a similar trend, the reconstruction score features instead a monotonic decrease with $\gamma_1$.
This can be explained by the fact that near the phase transition the system develops long-range correlations, making it hard to recover the local structure of connections.
On the contrary, for small values of $\gamma_1$ a node is statistically correlated only with its first neighbors, allowing for a more precise reconstruction of the network topology.

\clearpage

\section{Analytical computations for SBM networks and MOU process}

\subsection{Spectral gap of SBM networks}

To compute the expected spectral gap for SBM networks we perform computations similar to the ones presented in \cite{Farkas2001, Nadakuditi2012}.

Let us consider an SBM network with $Q$ communities of equal size $n$, and probability of connecting nodes within or across communities $p_{in}$, $p_{out}$.
It is possible to decompose the adjacency matrix into expected matrix plus fluctuations $A = \langle A \rangle + X$.
The fluctuations have zero mean and variance $Var(X_{ij}) = p_\alpha(1 - p_\alpha)$, with $p_\alpha = p_{in},\ p_{out}$ depending on whether $i$ and $j$ are in the same community or not.
For sparse graphs ($p_{\alpha}<<1$), $Var(X_{ij}) \simeq p_\alpha$, and the average row variance is $np_{in} + (N-n)p_{out} \simeq \langle k\rangle$, where $\langle k\rangle$ is the average degree.

The largest eigenvalue of $\langle A \rangle$ is $\langle k\rangle$, corresponding to the constant eigenvector $v_0=N^{-1/2}(1,1,...,1)$.
Then there are $Q-1$ ``community eigenvalues" $\mu_{comm}=n(p_{in}-p_{out})$ corresponding to the community eigenvectors $v_{1,...Q-1}$.
The other eigenvalues are centered near 0 and their distribution in the limit of large $N$ can be computed via Wigner's semicircle law \cite{Nadakuditi2012}.
For the symmetric random matrix $X$ with independent entries and row variance $\langle k \rangle$ the ``noise" eigenvalues fall in the interval $\big[-2\sqrt{\langle k\rangle},\ 2\sqrt{\langle k\rangle} \big]$.
Thus, the spectral gap of $A$ separating the community eigenvalues from the noise ones is
\begin{equation}
    \Delta_\mu = n(p_{in}-p_{out}) - 2\sqrt{\langle k\rangle} \ .
    \label{eq:spectral_gap}
\end{equation}

In our case we are interested in the spectrum of $L$ rather than $A$.
The diagonal matrix of the degrees is $D = \langle D \rangle + \Delta D$, with $\langle D \rangle = \langle k\rangle I$ and $\Delta D = \text{diag} \big( \sum_j X_{ij} \big)$, which gives
\begin{equation}
    L = D-A = \langle k \rangle I - \langle A \rangle + \Delta D - X = \langle L \rangle + X' \ ,  
\end{equation}
where we have set $X' = \Delta D - X$.
This implies that the relationship between the expected eigenvalues of $A$ and the ones of $L$ is
\begin{equation}
    \lambda_i = \langle k\rangle - \mu_i
\end{equation}
and $\langle L\rangle$ and $\langle A\rangle$ have therefore the same spectral gap \eqref{eq:spectral_gap}, $\Delta_\lambda = \Delta_\mu$.
The perturbation $X'$ broadens the noise eigenvalues around $\langle k \rangle$ beyond the adjacency estimate $\big[-2\sqrt{\langle k\rangle},2\sqrt{\langle k\rangle} \big]$, because the degree fluctuations $\Delta D_{ii}$ are of order $\sqrt{\langle k\rangle}$ as well.
The estimate $\Delta\lambda=n(p_{in}-p_{out})-2\sqrt{\langle k\rangle}$ 
is therefore an optimistic estimate of the gap of $L$.
However, $p_{in}$ is not small in our simulations ($p_{in}=0.5$--$0.8$), so the sparse approximation $Var(X_{ij})\simeq p_\alpha$ also overestimates the adjacency noise: for $p_{in}=0.8$ and $p_{out}=0.001$ the noise radius is $2\sqrt{\langle k\rangle}\simeq7.0$, against $\simeq3.3$ with $Var(X_{ij})=p_\alpha(1-p_\alpha)$.
The two approximations partly compensate, and the estimate agrees with the measured gap (Fig.~3b of the main text).
Our analytical results rely only on $\langle L\rangle$, and the fluctuations enter only through the validity of the three-rate approximation presented below.

\subsection{Derivation of $PG_c,\ \Gamma_c,\ \Delta_c$ for a MOU process on SBM networks}

Let us consider the MOU process, as defined in the previous section, taking place over an SBM network.
Here we provide closed-form expressions for the predictability gain, causal decoupling, and downward causation at the community scale.
Such expressions show that averaging the nodes' signals over the communities leads to an increase in TDMI.

In the MOU process, the stationary distribution of $\textbf{x}$ is Gaussian, with equal-time and lagged covariance matrices given by \cite{Barnett2009}:
\begin{equation}
    \Sigma(0) = \frac{\sigma^2}{2}M^{-1},
    \hspace{1cm}
    \Sigma(h) = \langle \textbf{x}(t+h) \textbf{x}^T(t) \rangle = e^{-hM} \Sigma(0) \ ,
    \label{eq:cov_matrix}
\end{equation}
with $M=(aI+cL)$.
Importantly, the symmetry of $M$ implies $\Sigma(h) = \Sigma(h)^T$, meaning that the dynamics is reversible.
We now consider the coarse-grained network partitioned into Q communities $C_{\alpha=1,...,Q}$ of equal size $n=N/Q$.
The macroscopic variables are obtained by averaging the corresponding microscopic ones, and they are also Gaussian by construction:
\begin{equation}
    V_\alpha(t) = \frac{1}{n} \sum_{i \in C_\alpha} x_i(t) =: \frac{1}{\sqrt{n}}\textbf{u}_\alpha^T \textbf{x}(t) \ .
\end{equation}
Here, $\textbf{u}_\alpha$ is the normalized indicator vector of community $\alpha$ satisfying $\textbf{u}_\alpha^T \textbf{u}_\beta = \delta_{\alpha\beta}$.
According to our definitions, every term in $PG,\ \Gamma,\ \Delta$ is a time-delayed mutual information, that for Gaussian variables can be written as:
\begin{equation}
    TDMI(A,B) = I\big[A(t),B(t+1) \big] = -\frac{1}{2} \log(1-\rho_{AB}^2) \ .
\end{equation}
We thus need to compute the following terms, corresponding to the TDMI elements 
$V_\alpha\rightarrow V_\alpha$, $X_i\rightarrow V_\alpha$, and $X_i\rightarrow X_j$ respectively:
\begin{equation}
    \rho_{\alpha \alpha}(h) = \frac{\textbf{u}_\alpha^T \Sigma(h) \textbf{u}_\alpha}{\textbf{u}_\alpha^T \Sigma(0) \textbf{u}_\alpha} ,
    \hspace{1cm}
    \rho_{i \alpha}(h) = \frac{\textbf{u}_\alpha^T \Sigma(h) \textbf{e}_i}{\sqrt{\Sigma_{ii}(0) \textbf{u}_\alpha^T \Sigma (0)\textbf{u}_\alpha}} ,
    \hspace{1cm}
    \rho_{ij}(h) = \frac{\Sigma_{ij}(h)}{\sqrt{\Sigma_{ii}(0) \Sigma_{jj}(0)}} \ .
    \label{eq:MOU_correlations}
\end{equation}

Expanding the dynamics \eqref{eq:MOU_process} in the Laplacian eigenpairs $(\lambda_k,\ \bm{\phi}_k)$ yields:
\begin{equation}
    dz_k = -\gamma_k z_k dt + \sigma d\tilde{W} \ ,
    \hspace{1cm}
    \Sigma_{ij}(h) = \frac{\sigma^2}{2} \sum_k \frac{\phi_k(i) \phi_k(j)}{\gamma_k}e^{-h\gamma_k} \ ,
\end{equation}
with $z_k(t) = \textbf{x}(t) \cdot \bm{\phi}_k$ being the dynamics projected onto the $k$-th Laplacian eigenvector and $\gamma_k = a + c\lambda_k$ playing the role of a relaxation rate.
This allows to rewrite \eqref{eq:MOU_correlations} as a function of $(\lambda_k,\ \bm{\phi}_k)$.
We define the projection of the $k$-th eigenvector onto the community $\alpha$ as $\psi_k(\alpha) = \textbf{u}^T_\alpha \bm{\phi}_k$, obtaining:
\begin{equation}
    \rho_{\alpha \alpha}(1) = \dfrac{\sum_k \psi_k(\alpha)^2 \frac{1}{\gamma_k} e^{-\gamma_k}} {\sum_k \psi_k(\alpha)^2 \frac{1}{\gamma_k}} ,
    \hspace{0.7cm}
    \rho_{i \alpha}(1) = \dfrac{\sum_k \phi_k(i)\psi_k(\alpha) \frac{1}{\gamma_k} e^{-\gamma_k}} { \sqrt{ \big(\sum_k \phi_k(i)^2 \frac{1}{\gamma_k} \big) \big(\sum_k \psi_k(\alpha)^2 \frac{1}{\gamma_k} \big) }} ,
    \hspace{0.7cm}
    \rho_{ii}(1) = \frac{\sum_k \phi_k(i)^2 \frac{1}{\gamma_k}e^{-\gamma_k}}{\sum_k \phi_k(i)^2\frac{1}{\gamma_k}} \ .
    \label{eq:covariances_tdmi}
\end{equation}
Note that $\rho_{\alpha \alpha}(1)$ is a weighted average of mode-specific autocorrelations ($e^{-\gamma_k}$).
Each mode is weighted by $1/\gamma_k$, so slow modes carry the largest weight per mode and decay the slowest.

The scale separation of SBM networks makes it possible to estimate eqs. \eqref{eq:covariances_tdmi} via a three-rates approximation.
Random matrix theory ensures that the eigenvalues of $L$ of an SBM network are split in three groups if $\Delta\lambda>0$.
First, the eigenvalue $\lambda_0=0$ that is related to the constant eigenvector (see also previous section).
Second, a number $Q-1$ of community eigenvalues, that on average read $\lambda_s = \langle k \rangle - n(p_{in}-p_{out}) = Np_{out}$.
Third, $N-Q$ eigenvalues that correspond to the fast diffusion modes.
This enables us to estimate the order of magnitude of $\phi_k(i)^2$ in the three cases: $k=0$ (global mode), $0< k<Q$ (slow modes), and $Q\leq k<N$ (fast modes).

Let us begin with the microscopic term $\rho_{ii}$.
First, $\bm{\phi}_0 = N^{-1/2}(1,1,...,1)$, so that $\phi_0(i)^2 = 1/N$.
To compute the contribution of the slow modes, we note that the slow Laplacian eigenvectors are block-constant, and can be expanded as
\begin{equation}
    \bm{\phi}_k = \sum_{\alpha=1}^Q \psi_k(\alpha)\textbf{u}_\alpha, \hspace{1cm}
    \phi_k(i) = \frac{\psi_k(\alpha_i)}{\sqrt{n}}
    \hspace{1cm} 
    k=0,...,Q-1 \ ,
    \label{eq:def_psi}
\end{equation}
where $\alpha_i$ denotes the community to which node $i$ belongs and $\psi_k(\alpha) = \textbf{u}^T_\alpha \bm{\phi}_k$.
Since the $\textbf{u}_\alpha$ are orthonormal, the $\psi_k(\alpha)$ form a $Q\times Q$ matrix with orthonormal columns, because $\bm{\phi}_k^T \bm{\phi}_l = \sum_\alpha \psi_k(\alpha) \psi_l(\alpha) = \delta_{kl}$.
Such matrix is therefore orthogonal, implying that also its rows are orthonormal:
\begin{equation}
    \sum_{k=0}^{Q-1} \psi_k(\alpha)\psi_k(\beta) = \delta_{\alpha\beta} \ .
    \label{eq:normalization_psi}
\end{equation}
We can now derive
\begin{equation}
    \sum_{k=1}^{Q-1} \phi_k(i)^2 = \frac{1}{n} \sum_{k=0}^{Q-1} \psi_k(\alpha_i)^2 - \frac{1}{N} = \frac{1}{n} - \frac{1}{N} = \frac{Q-1}{N} \ ,
\end{equation}
where we have subtracted the term related to the constant mode in order to leverage the orthonormality relation.
Lastly, we exploit the completeness of the eigenbasis $\sum_{k=0}^{N-1} \phi_k(i)^2 = 1$ to derive the contribution of the fast modes:
\begin{equation}
    \sum_{k=Q}^{N-1} \phi_k(i)^2 = 1 - \frac{1}{N} - \frac{Q-1}{N} = \frac{N-Q}{N}
\end{equation}
Overall, every single mode contributes with $1/N$ on average, independently of its type, so that we can approximately write:
\begin{equation}
    \rho_{ii} (1) \simeq \frac{\frac{1}{\gamma_0}e^{-\gamma_0} + \frac{Q-1}{\gamma_s} e^{-\gamma_s} + \frac{N-Q}{\gamma_f} e^{-\gamma_f}}{\frac{1}{\gamma_0} + \frac{Q-1}{\gamma_s} + \frac{N-Q}{\gamma_f}} \ .
    \label{eq:rho_ii}
\end{equation}

For the macroscopic variables, the contribution of the constant mode is $(\textbf{u}_\alpha^T\bm{\phi}_0)^2 = 1/Q$.
The slow modes term is derived by \eqref{eq:normalization_psi}
\begin{equation}
    \sum_{k=1}^{Q-1} \psi_k(\alpha)^2 = 1 - \frac{1}{Q}
\end{equation}
And the completeness condition $\sum_k (\textbf{u}^T_\alpha \bm{\phi}_k)^2 = ||\textbf{u}_\alpha||^2 = 1$,
implies $\sum_{k=Q}^{N-1} \psi_k(\alpha)^2 = 0$.
Therefore, the macroscopic correlation is
\begin{equation}
    \rho_{\alpha\alpha}(1) \simeq \frac{\frac{1}{\gamma_0}e^{-\gamma_0} + \frac{Q-1}{\gamma_s} e^{-\gamma_s}}{\frac{1}{\gamma_0} + \frac{Q-1}{\gamma_s}} \ .
    \label{eq:rho_alpha_alpha}
\end{equation}

Lastly we need to compute the cross-term in the numerator of $\rho_{i \alpha}$.
The zero mode contributes with $\phi_0(i) \psi_0(\alpha) = 1/\sqrt{NQ} = 1/(Q\sqrt{n})$.
Using \eqref{eq:def_psi} and subtracting the zero mode we get
\begin{equation}
    \sum_{k=0}^{Q-1} \phi_k(i) \psi_k(\alpha) = \frac{\delta_{\alpha\alpha_i}}{\sqrt{n}}
    \hspace{0.5cm}
    \Longrightarrow
    \hspace{0.5cm}
    \sum_{k=1}^{Q-1} \phi_k(i) \psi_k(\alpha) = \frac{Q\delta_{\alpha\alpha_i} - 1}{Q\sqrt{n}} \ .
\end{equation}
The completeness condition reads $\sum_{k=0}^{N-1} \phi_k(i) \psi_k(\alpha) = \delta_{\alpha \alpha_i}/\sqrt{n}$ and implies that the contribution of the fast modes is null.
When computing causal decoupling and downward causation we assume that $i\in \alpha$, i.e. $\delta_{\alpha \alpha_i}=1$, and the three-rates expansion yields
\begin{equation}
    \rho_{i \alpha}(1) \simeq \frac{\frac{1}{\gamma_0}e^{-\gamma_0} + \frac{Q-1}{\gamma_s} e^{-\gamma_s} }
    {\sqrt{ \big(\frac{1}{\gamma_0} + \frac{Q-1}{\gamma_s} + \frac{N-Q}{\gamma_f} \big) \big(\frac{1}{\gamma_0} + \frac{Q-1}{\gamma_s} \big) } }\ .
    \label{eq:rho_ialpha}
\end{equation}

We can now derive explicit relations for the three informational quantities.
The predictability gain at lag $h=1$ is defined as the difference between average TDMI at the community and at the microscopic scale:
\begin{equation}
    PG_c = \langle TDMI \rangle_{macro} - \langle TDMI \rangle_{micro}  = 
    -\frac{1}{2Q} \sum_{\alpha=1}^Q \log (1 - \rho_{\alpha\alpha}^2(1)) + \frac{1}{2N} \sum_{i=1}^N \log (1 -  \rho_{ii}^2(1)) \ .
\end{equation}
Applying the three-rates approximation gives (we drop the dependency on time for simplicity):
\begin{equation}
    PG_c \simeq \frac{1}{2} \log \bigg( \frac{1-\rho_{ii}^2}{1-\rho_{\alpha\alpha}^2} \bigg) \ .
    \label{eq:tdmi_gain}
\end{equation}
Similarly, the average causal decoupling of a community-level macronode is given by
\begin{equation}
    \Gamma_c \simeq \frac{1}{2} \log \bigg( \frac{1-\rho_{i\alpha}^2}{1-\rho_{\alpha\alpha}^2} \bigg) \ .
    \label{eq:CD_theory}
\end{equation}
To derive the expression for downward causation, note that at the steady state reversibility ensures $I(V^\alpha_t,X^i_{t+1})=I(X^i_t,V^\alpha_{t+1})=-\frac12\log(1-\rho_{i\alpha}^2)$.
Furthermore, for $i\neq j$ in the same community, the group sums of $\phi_k(i)\phi_k(j)$ are $\tfrac1N$ (global), $\tfrac{Q-1}{N}$ (slow) and $-\frac{Q}{N}$ (fast), the last because the fast modes must cancel the block part, since the completeness condition gives $\sum_k\phi_k(i)\phi_k(j)=0$.
Therefore, the fast term enters with opposite signs
\begin{equation}
    \rho_{ij} = \frac{ \big(\frac{1}{\gamma_0}+\frac{Q-1}{\gamma_s} \big) \rho_{\alpha\alpha}-\tfrac{Q}{\gamma_f}e^{-\gamma_f}}{\frac{1}{\gamma_0} + \frac{Q-1}{\gamma_s} + \frac{N-Q}{\gamma_f}} <
    \rho_{ii} = \frac{\big(\frac{1}{\gamma_0}+\frac{Q-1}{\gamma_s} \big) \rho_{\alpha\alpha} + \frac{N-Q}{\gamma_f}e^{-\gamma_f}}{\frac{1}{\gamma_0} + \frac{Q-1}{\gamma_s} + \frac{N-Q}{\gamma_f}} \ ,
\end{equation}
and the inner maximum in the definition of $\Delta(V^\alpha)$ is given by the autocorrelation $\rho_{ii}$.
This makes it possible to write downward causation as
\begin{equation}
    \Delta_c \simeq \frac{1}{2} \log \bigg( \frac{1-\rho_{ii}^2}{1-\rho_{i\alpha}^2} \bigg) \ .
    \label{eq:DC_theory}
\end{equation}

The terms $\rho_{ii}, \ \rho_{\alpha\alpha},\ \rho_{i\alpha}$ are given by eqs. \eqref{eq:rho_ii}, \eqref{eq:rho_alpha_alpha}, \eqref{eq:rho_ialpha}, and the relaxation rates can be expressed in terms of the parameters of the SBM ensemble and of the MOU dynamics:
\begin{align}
    &\gamma_0 = a + c \lambda_0 = a \\
    &\gamma_s = a + c \lambda_s = a + cNp_{out}\ ,\\
    &\gamma_f = a + c \lambda_f = a + c\big[ np_{in} + (N-n)p_{out} \big] \ .
\end{align}
These approximations provide a direct prediction to be tested against numerical simulation.
Finally, by summing eqs. \eqref{eq:CD_theory} and \eqref{eq:DC_theory}
one can verify that the sum rule discussed below holds in this three-rates approximation.

\subsection{Sum rule}

From previous calculations it is immediate to see that  $PG_c = \Gamma_c + \Delta_c$.
Under some specific assumptions, this sum rule can be stated more generally as a property of the information metrics, independently of the interaction network.
Let us assume that: \textit{(i)} the dynamics is reversible, i.e. $I(X^i_t,V^\alpha_{t+1}) = I(V^\alpha_t,X^i_{t+1})\ \forall i \in \alpha$;
\textit{(ii)} the members of a macroscopic variable $\alpha$ are exchangeable, so that $I(V^\alpha_t,X^i_{t+1}) = I(V^\alpha_t,X^j_{t+1})$ and $I(X^i_t,X^i_{t+1}) = I(X^j_t,X^j_{t+1}) \forall i,j \in \alpha$;
\textit{(iii)} each microscopic variable is its own best predictor: $\max_i I(X^i_t,X^j_{t+1}) =  I(X^j_t,X^j_{t+1})\ \forall j \in \alpha$.
Then from the definitions of $\Gamma$ and $\Delta$ it follows that
\begin{equation}
    PG(V^{\alpha}) = I(V^{\alpha}_t,V^{\alpha}_{t+1}) - I(X^i_t,X^i_{t+1}) = \Gamma(V^\alpha) + \Delta(V^\alpha) \ .
    \label{eq:sum_rule}
\end{equation}
All three hypothesis are satisfied by the MOU process in the three-rates approximation and the relationship $PG_c = \Gamma_c + \Delta_c$ is just a specific instance of \eqref{eq:sum_rule} with $\alpha$ denoting the community-level macronodes.

\subsection{Positivity of the metrics}

The predictability gain \eqref{eq:tdmi_gain} is positive whenever $\rho_{\alpha\alpha}>\rho_{ii}$.
Let us define the coefficients
\begin{equation}
    b_0 = \frac{1}{\gamma_0},
    \hspace{1cm}
    b_s = \frac{Q-1}{\gamma_s},
    \hspace{1cm}
    b_f = \frac{N-Q}{\gamma_f},
    \hspace{1cm}
    B = b_0 + b_s + b_f \ .
\end{equation}
Substituting in eqs. \eqref{eq:rho_ii}, \eqref{eq:rho_alpha_alpha} we have
\begin{equation}
    \rho_{\alpha\alpha}(B-b_f) = b_0 e^{-\gamma_0} + b_s e^{-\gamma_s},
    \hspace{1cm}
    \rho_{ii} = \frac{b_f}{B}e^{-\gamma_f} + \big(1 - \frac{b_f}{B} \big)\rho_{\alpha\alpha},
    \hspace{1cm}
    \rho_{\alpha\alpha} - \rho_{ii} = \frac{b_f}{B}\big(\rho_{\alpha\alpha} - e^{-\gamma_f} \big) \ .
    \label{eq:rho_relations}
\end{equation}
The factor $\frac{b_f}{B}$ is always positive by construction, so the sign is determined by $\rho_{\alpha\alpha} - e^{-\gamma_f}$.
Assuming $c>0$ and $p_{in}>p_{out}$ implies $\gamma_f>\gamma_s$;
moreover,
$\rho_{\alpha\alpha}$ is a weighted average of $e^{-\gamma_0}$ and $e^{-\gamma_s}$, therefore the following holds:
\begin{equation}
    e^{-\gamma_f} < e^{-\gamma_s} \leq \rho_{\alpha\alpha} \leq e^{-\gamma_0}
    \hspace{0.5cm}
    \Longrightarrow{}
    \hspace{0.5cm}
    \rho_{\alpha\alpha} - e^{-\gamma_f} >0,
    \label{eq:boud_rho_aa}
\end{equation}
proving that $PG_c>0$.
This demonstrates that averaging the signals of nodes belonging to the same community is expected to produce an increase in predictability.
Additionally, it is easy to see that $\rho_{\alpha\alpha} > \rho_{i\alpha}$, which implies $\Gamma_c >0$.

On the contrary, downward causation cannot be proven to be unconditionally positive.
Using \eqref{eq:rho_relations} one can derive
\begin{equation}
    \rho_{i\alpha} = s \rho_{\alpha\alpha} \ ,
    \hspace{1cm}
    \rho_{ii} = s^2 \rho_{\alpha\alpha} + (1-s^2)e^{-\gamma_f} \ ,
\end{equation}
where $s = \sqrt{1-b_f/B}$. Then
\begin{equation}
    \Delta_c >0 \iff \rho_{i\alpha}-\rho_{ii}>0 \iff \rho_{\alpha\alpha} > \big(1 + \frac{1}{s} \big) e^{-\gamma_f} \ .
\end{equation}
Due to \eqref{eq:boud_rho_aa}, a sufficient (but not necessary) condition is
\begin{equation}
    e^{-\gamma_s} > \big(1 + \frac{1}{s} \big) e^{-\gamma_f}
    \hspace{0.5cm} \Longrightarrow \hspace{0.5cm}
    \gamma_f - \gamma_s > \ln \big( 1 + \frac{1}{s} \big) \ .
\end{equation}
Unlike $\Gamma_c$,which is positive for any $n>1$ because $s<1$ (even for uncoupled units, $c=0$, where $PG_c=0$), and $PG_c$, whose positivity follows from $\gamma_f>\gamma_s$ alone, $\Delta_c$ is guaranteed to be positive only for sufficiently well-separated communities.

\subsection{Effective diffusion time in dynamics-driven coarse-graining}

To prove the connection between the $h$-lagged covariance matrix $\Sigma(h)$ and the network propagator $K(\tau)$ let us consider the identity
\begin{equation}
    \frac{d}{ds}e^{-Ms}=-Me^{-Ms}
\end{equation}
where $M=aI+cL$. Integrating in $s$ from 0 to $\infty$ gives
\begin{equation}
    I = M \int_0^\infty e^{-Ms}\ ds
    \hspace{0.5cm} \Longrightarrow \hspace{0.5cm}
    M^{-1} = \int_0^\infty e^{-Ms}\ ds\ .
\end{equation}
From \eqref{eq:cov_matrix} we have
\begin{align}
    \Sigma(h) &= \frac{\sigma^2}{2} e^{-hM} M^{-1}
    = \frac{\sigma^2}{2} \int_0^\infty e^{-(h+s)M}\ ds \\
    &= \frac{\sigma^2}{2}e^{-ah} \int_0^\infty e^{-as} K(c(h+s)) \ ds 
    = \frac{\sigma^2}{2a}e^{-ah}K(ch) \mathbb{E}_{s \sim \text{Exp}(a)}\big[K(cs)\big] \ ,
    \label{eq:covariance_to_propagator}
\end{align}
where $s$ follows the exponential distribution $P(s)=ae^{-as}$.
Expanding the propagator in the Laplacian eigenbasis we get
\begin{equation}
    \mathbb{E}_s\big[K(cs)\big] = \sum_{k=0}^{N-1} \bm{\phi}_k \bm{\phi}_k^T \int_0^\infty a e^{-(a+c\lambda_k)s}\ ds = \sum_{k=0}^{N-1} \frac{\bm{\phi}_k \bm{\phi}_k^T}{1+y_k} \ ,
\end{equation}
where $y_k = c\lambda_k/a$.
At leading order $\frac{1}{1+y_k} = 1-y_k + O(y_k^2)$ and also $e^{-y_k} = 1-y_k + O(y_k^2)$, so for $y_k\ll1$ (slow modes) we can approximate
\begin{equation}
    \mathbb{E}_s\big[K(cs)\big] \simeq \sum_{k=0}^{N-1} \bm{\phi}_k \bm{\phi}^T e^{-c\lambda_k/a} = K\big(\frac{c}{a}\big) \ .
\end{equation}
Inserting this in \eqref{eq:covariance_to_propagator} gives
\begin{equation}
    \Sigma(h) \simeq \frac{\sigma^2}{2a}e^{-ah}K(\tau_{eff}), 
    \hspace{1cm}
    \tau_{eff} = c\big(h+\frac{1}{a}\big) \ .
    \label{eq:tau_eff_law}
\end{equation}
The condition $y_k\ll1$, however, does not hold for all modes at the parameters used in the paper.
With $c=a=0.5$ we have $y_k=\lambda_k$: the community modes have $y_s=Np_{out}=0.3$ for the SBM networks of Figs.~2 and~4 of the main text, but the fast modes have $y_f=\lambda_f\simeq7.8$.
The average can instead be written exactly, mode by mode.
Using $1/(1+y_k)=e^{-\ln(1+y_k)}$ in \eqref{eq:covariance_to_propagator} gives
\begin{equation}
    \Sigma(h) = \frac{\sigma^2}{2a}e^{-ah} \sum_{k=0}^{N-1} e^{-\lambda_k\tau_k}\,\bm{\phi}_k\bm{\phi}_k^T ,
    \hspace{1cm}
    \tau_k = ch + \frac{\ln(1+y_k)}{\lambda_k} = c\Big(h+\frac{\ln(1+y_k)}{a\,y_k}\Big) \ ,
    \label{eq:tau_k}
\end{equation}
with $\tau_0=\tau_{eff}$ for the zero mode.
Since $\ln(1+y)/y$ decreases from 1 at $y\to0$ to 0 as $y\to\infty$, each mode is propagated over an effective time $\tau_k\in(ch,\tau_{eff}]$ that decreases with $\lambda_k$.
The law \eqref{eq:tau_eff_law} is the slow-mode limit of \eqref{eq:tau_k}.
It is a fair approximation for the community modes ($\tau_s\simeq1.37$, against $\tau_{eff}=1.5$), but the fast modes are propagated over a shorter time ($\tau_f\simeq0.78$), which approaches $ch$ as $y_k\to\infty$.
The conclusion drawn in the main text does not depend on the approximation: every mode is propagated over $\tau_k>ch=0.5>\tau_{min}$.

\clearpage

\section{Coarse-graining schemes}

Choosing a proper coarse-graining procedure is a key element in our framework.
The growing literature on network renormalization provides several methods to probe networks at different scales, each aiming to preserve specific properties along renormalization (see \cite{Gabrielli2025} and references therein).
In this section we motivate our choice of a Laplacian-based coarse-graining and explore alternative structure-driven and dynamics-driven approaches.

\subsection{Issues of Laplacian Renormalization Group}

In the original formulation, the Laplacian Renormalization Group (LRG) is an iterative scheme.
First, a $\tau$ value is selected to build the propagator $K(\tau)$ that defines the coarse-graining.
Then a new Laplacian, corresponding to the compressed network, is computed and the procedure is repeated until the network is reduced to a single macronode \cite{Villegas2023}.
However, the choice of $\tau$ is somewhat arbitrary.
For this reason, and to allow a fairer comparison with the method we employ, we follow a different path.
We avoid selecting a specific $\tau$ and vary instead its value continuously to scan different scales.
Apart from this, the coarse graining scheme we consider is the one of \cite{Villegas2023}, based on the density matrix and on the meta-graph (the details can be found in the original paper \cite{Villegas2023}).
Consequently, $\tau$ here plays the role of a scale parameter, just as $d$ does in the method we use.

\begin{figure}[ht!]
    \centering
    \includegraphics[width=0.95\textwidth]{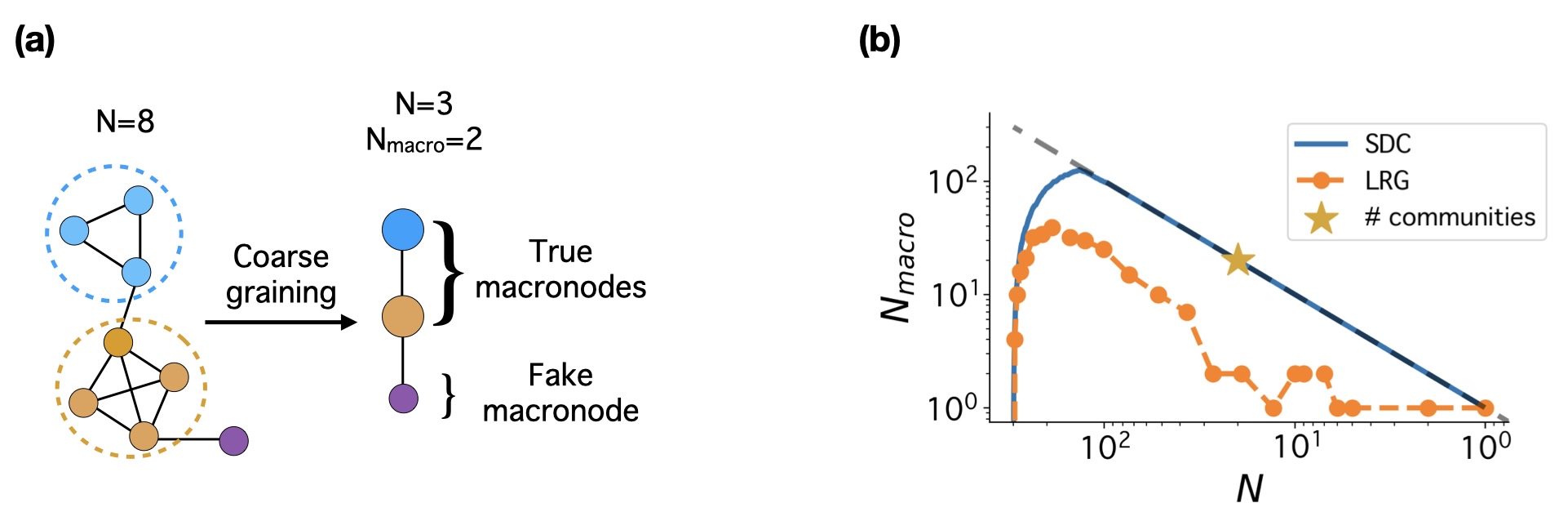}
    \caption{\textbf{The issue of true macronodes in the Laplacian Renormalization Group.}
    \textbf{(a)} Example of true and fake macronodes produced by a coarse-graining.
    \textbf{(b)} Number of true macronodes ($N_{macro}$) versus total number of nodes in an SBM network for the two coarse-graining approaches.
    The dashed line and the star denote respectively the diagonal $N=N_{macro}$ and the point $N=N_{macro}=20$, i.e. the number of communities in the original network.
    The initial SBM network is structured into communities of 15 nodes each, with $p_{in}=0.3,\ p_{out}=0.01$.
    }
    \label{fig:LRG_CDR_Ntrue}
\end{figure}

We now illustrate that such an LRG presents some structural issues that are incompatible with our goals.
We apply the LRG to an SBM network and monitor the proportion of what we call ``true macronodes'', i.e. nodes resulting from the merger of two or more micronodes.
Indeed, it is possible that micronodes are copied into themselves along coarse-graining so that, although the network is compressed overall, the coarse-graining does not actually involve all nodes (Fig. \ref{fig:LRG_CDR_Ntrue}a).
This scenario appears to be a systematic issue of the LRG rather than an occasional event (Fig. \ref{fig:LRG_CDR_Ntrue}b).
Despite the high modularity of the network considered, the LRG generates few true macronodes that act as sinks, first incorporating neighboring nodes and then merging with each other.
At $N=20$ one would expect to observe 20 true macronodes, each resulting from the merger of an entire community, yet the LRG produces only 2 true macronodes and 18 fake ones, thus failing in recovering the planted partition.
This has important consequences for the analysis of information at macroscales.
If the majority of nodes has not been affected by coarse-graining, the associated signals remain unchanged, thus biasing any multiscale analysis of their informational content.

On the contrary, the communication distance method generates many more true macronodes that are first created independently and merged with each other only at later stages.
Moreover, it correctly identifies the ground truth partition: at $N=N_{macro}=20$ each macronode in the network contains all and only the nodes of a given community.

\subsection{Communication distance at different diffusion scales}

The coarse-graining scheme we employ preserves the Fourier-space interpretation of the LRG while solving the problem of macronode generation.
It leverages the network propagator $K(\tau) = e^{-\tau L}$ to build a communication distance $\mathcal{D}_{ij}=(1-\delta_{ij}) / K(\tau)_{ij}$ at a given diffusion time $\tau$ \cite{Villegas2025, FernandezIriondo2026}.
$\tau$ is the parameter defining the finest possible resolution scale at which the system is initially resolved.
In practice however, if one wants to scan a network starting from the level of local neighborhoods, a reasonable choice is to set $\tau = \tau_{min} = 1 / \lambda_{max}$, as discussed in the main text.

\begin{figure}[ht!]
    \centering
    \includegraphics[width=0.9\textwidth]{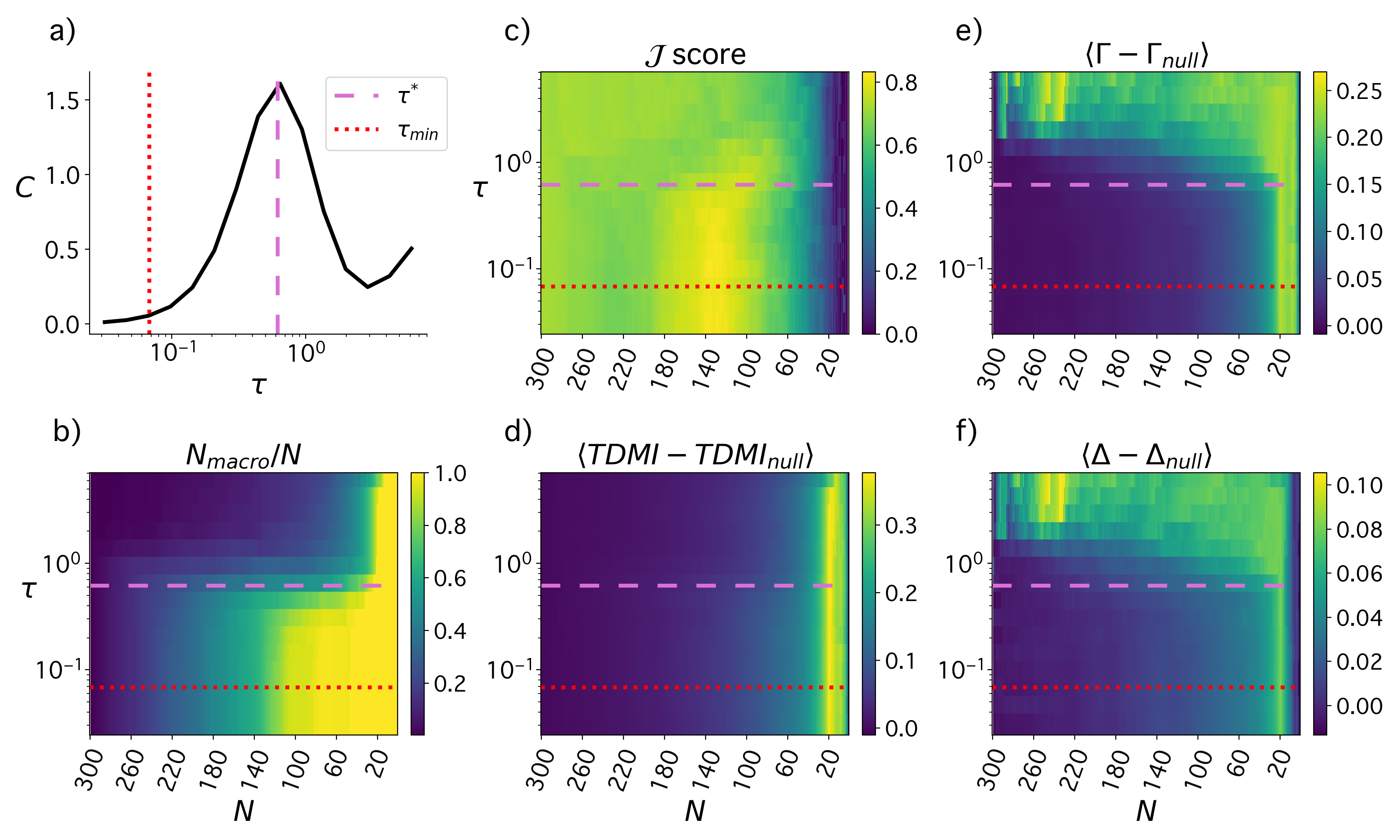}
    \caption{\textbf{Laplacian-based coarse-graining for different values of the diffusion parameter $\tau$.}
    \textbf{(a)} Profile of the specific heat associated with the network.
    \textbf{(b-f)} $N-\tau$ heatmaps of the quantities of interest: \textbf{(b) } proportion of true macronodes, \textbf{(c)} reconstruction score, \textbf{(d)} predictability, \textbf{(e)} causal decoupling and \textbf{(f)} downward causation, corrected by the values given by the null model.
    The red dotted line indicates the value $\tau_{min}=1/\lambda_{max}$ and the pink dashed line corresponds to $\tau^* = \text{argmax}(C)$.
    The structure and dynamics considered are an SBM network and an Ising-Glauber dynamics with the same parameters as in the main text.
        }
    \label{fig:Ntau_renorm}
\end{figure}

\begin{figure}[ht!]
    \centering
    \includegraphics[width=\textwidth]{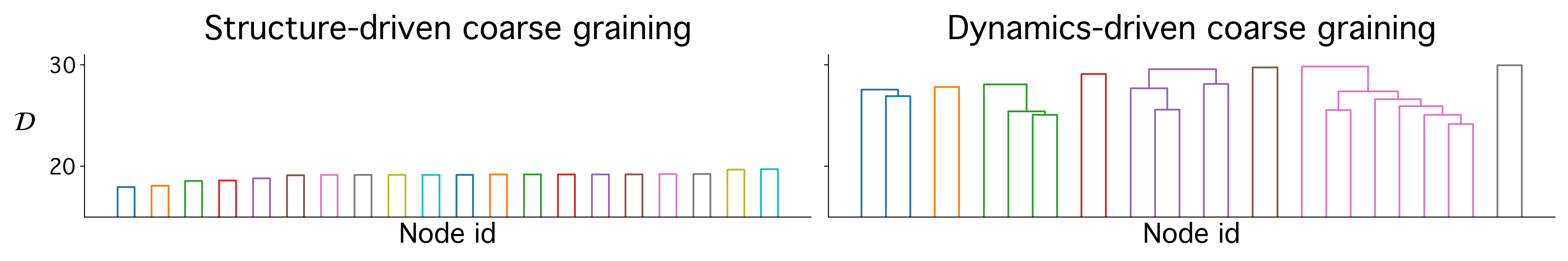}
    \caption{\textbf{Difference between early mergers of SDC and DDC.}
    The dendrograms show the hierarchical clustering related to the first 20 node mergers for an SDC and a DDC (MOU dynamics on an SBM network).
    In both cases the communication distance $\mathcal{D}$ is computed with $\tau=\tau_{min}=1/\lambda_{max}$, $\lambda_{max}$ being the maximum eigenvalue of the true and reconstructed Laplacian respectively.
    The resulting clusters correspond to the macronodes generated after 20 mergers. SDC produces 20 macronodes of size 2, whereas DDC generates 8 macronodes containing up to 8 micronodes.
    }
    \label{fig:dendrograms}
\end{figure}

Nevertheless, we check how our findings are affected by the choice of a greater $\tau$.
Taking an SBM network as a case study, we first compute its specific heat $C$ as described in \cite{Villegas2022, Villegas2023} (Fig. \ref{fig:Ntau_renorm}a).
Local maxima of $C$ indicate entropic transitions associated with an intrinsic scale of the network (the scale of communities in our example), hence we expect $\tau^* = \text{argmax}(C)$ to play a role also in the detection of emergent information.
Notably, the profile of the informational quantities throughout coarse-graining is robust across $\tau$ values as long as $\tau \lesssim \tau^*$ (Fig. \ref{fig:Ntau_renorm}b-f).
Beyond that threshold, all nodes within a community have approximately the same communication distance because it is not possible to resolve a finer scale.
Furthermore, for $\tau \gtrsim \tau^*$ the fraction of true macronodes remains low approximately until each community is condensed into a single macronode, i.e. $N=20$ (Fig. \ref{fig:Ntau_renorm}b), implying that the true macronodes generated at $N>20$ are bigger in size compared to the ones generated at same $N$ and lower $\tau$.
The same thing happens in a dynamics-driven coarse-graining defined at $\tau=\tau_{min}$ (see main text and Fig. \ref{fig:dendrograms}).
In both cases---SDC at $\tau>\tau^*$ and DDC at $\tau=\tau_{min}$---such larger macronodes drive the emergence of causal decoupling and downward causation since the first mergers (Fig. \ref{fig:Ntau_renorm}e,f and main text), illustrating through numerical experiments on the IG dynamics the correspondence between SDC and DDC that we found in a semi-analytic way for the MOU process (see main text and eq. \eqref{eq:tau_eff_law}).

\subsection{Phenomenological Renormalization}

An established approach to coarse-graining time series data is the Phenomenological Renormalization (PR) \cite{Meshulam2019}.
The idea of this method is first to compute all pairwise correlations between variables and then merge them by pairs in a greedy fashion, starting from the most correlated pair.
Signals are combined together via a suitable merging rule (e.g. taking the average), so that after one renormalization step the number of variables is halved.
Iterating this process yields a multiscale portrait of the time series data.

\begin{figure}[ht!]
    \centering
    \includegraphics[width=\textwidth]{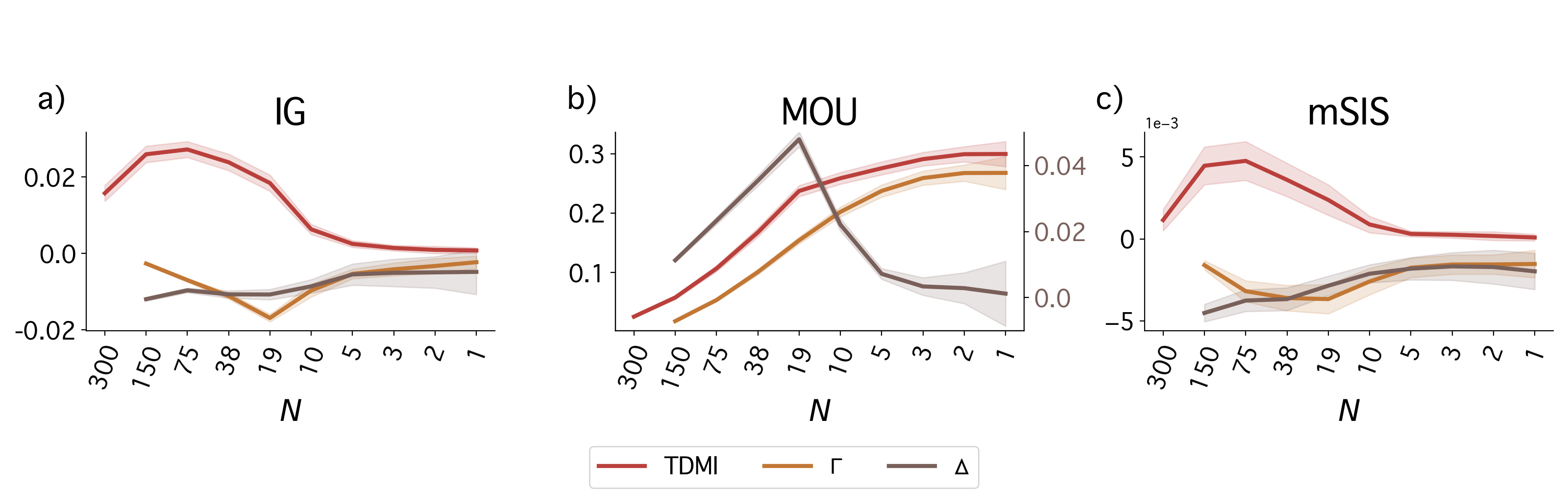}
    \caption{\textbf{Information-theoretic measures along phenomenological renormalization.}
    The panels show the results for \textbf{(a)} the Ising-Glauber dynamics, \textbf{(b)} the Multivariate Ornstein-Uhlenbeck process, \textbf{(c)} the modified SIS model.
    The parameters of SBM networks and dynamical models are as in the main text.
    }
    \label{fig:PR_SBM}
\end{figure}

We ask whether this technique provides the same informational landscape displayed by the dynamics-driven coarse-graining we employ.
For a fair comparison we apply the PR to the same synthetic time series considered in the main text---IG, MOU, and mSIS dynamics simulated on SBM networks---and employ TDMI as correlation measure between variables for the PR.
As for the Laplacian-based coarse-graining, signals are aggregated according to their nature: via majority vote for binary variables and via average for continuous ones.
For the IG and mSIS model we do not observe the emergence of causal decoupling nor downward causation, both remaining negative across renormalization (Fig. \ref{fig:PR_SBM}a,c).
Predictability also decays to zero after a first slight increase that is however one order of magnitude smaller than the values provided by the Laplacian-based scheme.
Furthermore, there is no match between the number of communities in the network and the degree of compression yielding the most information.

The picture is different for the MOU dynamics (Fig. \ref{fig:PR_SBM}b).
Here the PR provides emergent information, with a peak in downward causation where the number of macronodes equals approximately the number of communities ($N \sim 20$).
However, this is due to the linearity of the aggregation rule for merging Gaussian variables: the average of two signals at a certain renormalization step is equal to the average of the four signals that originated them at the previous step, apart from a normalization constant that does not influence information-theoretic measures.
Therefore, if the aggregation rule is linear it is irrelevant how the system reaches a given degree of compression and different coarse-graining schemes provide equally informative signals, as long as they converge to the same set of clusters.
The IG and mSIS time series are instead combined through a majority vote, whose non-linearity makes the sequence and hierarchy of mergers a crucial factor.

The main shortcoming of the PR is that it combines time series by pairs, heavily constraining the merging mechanism.
This iterative coarse-graining implicitly assumes hierarchical levels of interdependence among variables which are not guaranteed in general.
Laplacian-based approaches offer more flexibility on this aspect since macroscopic variables can be formed by an arbitrary number of microscopic ones.
This ultimately makes it possible to scan the system continuously without choosing any particular scale a priori.

\clearpage

\section{Connection with the work of Murphy \textit{et al.}}

The duality discussed in \cite{Murphy2024} unfolds along the temporal evolution of the dynamics.
For large $T$ a network is well reconstructable from the dynamics it supports but the latter is poorly predictable, whereas shorter time series foster predictability but obstruct reconstructability.
Even though in our setting predictability and reconstructability have a different meaning compared to \cite{Murphy2024}, it is worth exploring the role of the temporal duration of the time series of the node signals.

\begin{figure*}[ht!]
    \centering
    \includegraphics[width=0.9\textwidth]{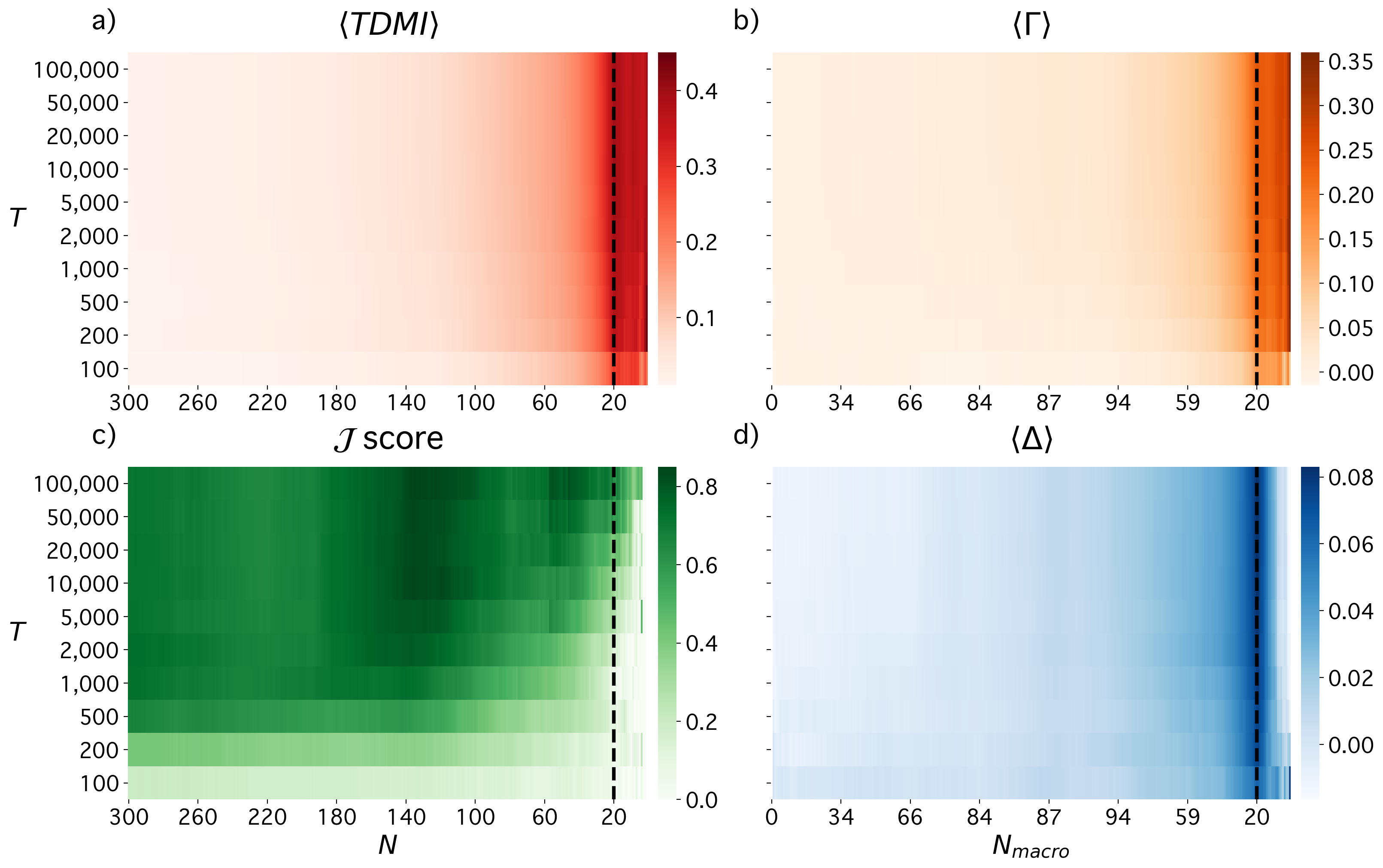}
    \caption{\textbf{Informational quantities across scales and time series length.}
    The values of TDMI, $\Gamma$ and $\Delta$ (a,b,d) are averaged over the nodes distribution for a single realization of the Ising-Glauber dynamics occurring over an SBM network. (c) shows the reconstruction score $\mathcal{J}$. The x-axis is the number of nodes $N$ in (a, c) and the number of true macronodes $N_{macro}$ in (b, d).
    All parameters used are the same as in the main text.
    }
    \label{fig:duality_heatmaps}
\end{figure*}

Figure \ref{fig:duality_heatmaps} shows the behavior of our informational measures across both spatial resolution (i.e. coarse-graining) and observation length.
Predictability, causal decoupling, and downward causation have consistent mean values for $T\gtrsim500$, i.e. over more than two orders of magnitude in $T$, while the shortest series ($T=100$) visibly deviate.
On the contrary, longer time series foster network inference at high levels of compression.
As a consequence, the scale-dependent duality observed in the main text takes place only as long as the number of time steps is not too large.

\clearpage

\section{Higher-order systems}

\subsection{Modeling hypergraphs with community structure}

We employ the following generative model to build hypergraphs with a desired community structure.
First, we divide $N$ nodes into communities whose number and sizes are specified by the user, akin to the standard SBM.
Second, we input the number and size of hyperedges, i.e. how many interactions and of what order will populate the hypergraph.
The last parameter to be fixed is the probability $p_{comm}$ of connecting nodes within the same community.

We randomly select a hyperedge and fill it with nodes belonging to the same community with probability $p_{comm}$; in this case both the community and the nodes inside it are chosen at random.
Otherwise, with probability $1-p_{comm}$ the nodes included in the hyperedge are sampled among all nodes, regardless of their community membership.
This procedure is iterated until all hyperedges are allocated.
High values of $p_{comm}$ result in a majority of intra-community connections, providing a modular structure with tunable orders of interaction.

\subsection{Coarse-graining and emergent information}

To extend our methodology to higher-order systems four ingredients are needed, namely a hypergraph (and its Laplacian), a higher-order dynamics, a suitable coarse-graining, and information-theoretic measures.
For simplicity, we will focus on systems with two- and three-body interactions only.
First, we employ our generative model of community hypergraphs and simulate an IG dynamics with two- and three-spins coupling (see above).

The coarse-graining method does not need any modification, provided that diffusion is described by a suitable hypergraph Laplacian.
Although Nurisso \textit{et al.} recently proposed a higher-order renormalization, their interpretation of a diffusion process is conceptually different from ours.
In their framework diffusion does not flow only between nodes through (hyper)edges, but more in general between hyperedges of size $k$ through hyperedges of size $m$ \cite{Nurisso2025}.
This process is conveniently described by the cross-order Laplacian $L_{(k,m)}$, which accounts for interactions occurring at order $m$ between objects of order $k$ \cite{Aktas2022}.
Such approach
is not suited for our purposes where nodes play instead a privileged role as dynamical units of the systems, whereas hyperedges (of any order) only represent dynamical coupling among them.
A more appropriate choice for us is therefore the multiorder Laplacian introduced in \cite{lucas2020}.
Put simply, this operator is a linear combination of Laplacian matrices, each accounting for a specific order of interaction $l$ among $l+1$ nodes.
Considering pairwise ($l=1$) and three-nodes ($l=2$) interactions, the multiorder Laplacian reads 
\begin{equation}
    L_{M} = \frac{1}{\theta_1 + \theta_2} \big[ \theta_1 L^{(1)} + \theta_2 L^{(2)} \big] \ ,
    \label{eq:multiorder_laplacian}
\end{equation}
with $L_{ij}^{(l)} = l k_i^{(l)} \delta_{ij} - A^{(l)}_{ij}$ is the Laplacian at order $l$. $k_i^{(l)}$ represents the degree of node $i$ at order $l$, i.e., the number of hyperedges of size $l+1$ in which $i$ is involved.
Likewise, $A^{(l)}_{ij}$ is the number of hyperedges of order $l$ connecting $i$ and $j$.
The parameters $\theta_1,\ \theta_2$ in eq. \eqref{eq:multiorder_laplacian} weight the relative importance of each order of interaction.
When considering the Ising model, it is natural to identify them with the coupling strengths appearing in the Hamiltonian \eqref{eq:hamiltonian_IG} $\theta_{1(2)} = \gamma_{1(2)}$.
In this way the order of interaction that mostly leads the dynamics also drives the coarse-graining.
Note that, contrarily to the original formulation of \cite{lucas2020}, we use a global normalization given by the total coupling strength $\gamma_1 + gamma_2$ instead of using the order-specific average degrees.

The last step is to extract useful information from the time series across scales.
While predictability, causal decoupling, and downward causation can be measured as in the case of pairwise systems, reconstructability needs further adjustments.
Previously the network reconstruction was based on the assumption that pairs of highly correlated time series usually correspond to connected nodes.
This approach cannot be directly applied to higher-order interactions, as pairwise correlations are not a reliable indicator of multi-body coupling \cite{robiglio2025a}.
Nevertheless, group interactions leave signatures in the time series data that can be retrieved via information theoretic measures and used to infer the underlying hypergraph structure.
In particular, it has been shown that triadic interactions can exhibit synergistic behavior, as measured by the total dynamical O-information ($dO_3$) \cite{robiglio2025a}.
This metric accounts for the balance between synergy and redundancy when evaluating the information that three variables $X^1,X^2,X^3$ convey about their joint future state.
$dO_3(X^1,X^2,X^3)<0$ indicates that the variables mostly interact in a synergistic way---the largest portion of information can be accessed only considering all of them jointly.
On the contrary, $dO_3(X^1,X^2,X^3)>0$ corresponds to a dominance of redundancy, meaning that most of the information can be retrieved even just considering some of the variables separately \cite{Stramaglia2021, robiglio2025a}.
This makes it possible to reconstruct triadic interactions based on the degree of synergy among node triplets, in the same way as links are inferred based on TDMI between node pairs.

There is though a computational issue to face.
For node pairs we can measure the TDMI for all possible combinations and consider the highest values as corresponding to links in the network, but at higher orders this becomes computationally demanding because of combinatorial explosion.
Following \cite{robiglio2025a}, we thus adopt a sampling strategy.
We consider all higher-order triangles and all pairwise triangles (i.e. cliques composed by 3 links) and sample a number $n_{rand}$ of random triplets (i.e. three nodes not forming a triangle).
We set $n_{rand}$ equal to the maximum between the number of higher-order triangles and the number of pairwise triangles, in order to balance the three classes.
We then measure the $dO_3$ for the three sets of triplets.
Given the number of true higher-order interactions $E_3$, we pick the $E_3$ most synergistic triangles among all the ones considered, and assume them to be the higher-order ones.
Finally, we compare the sets of original and inferred higher-order interactions via the Jaccard index.

\begin{figure}[t!]
    \centering
    \includegraphics[width=\textwidth]{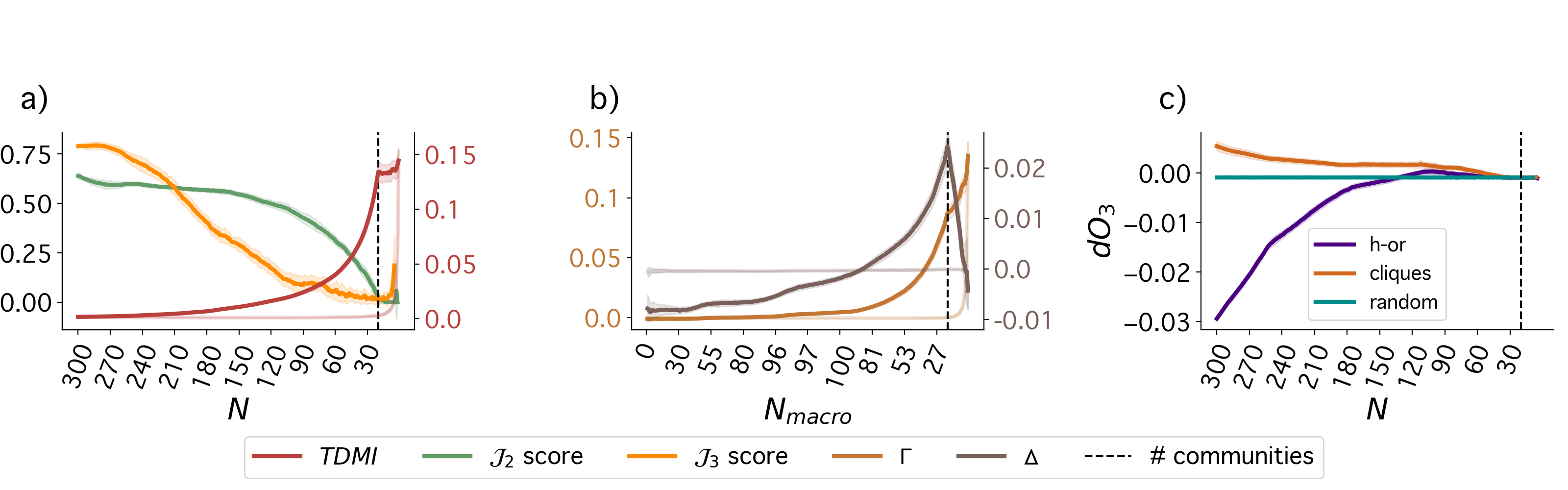}
    \caption{\textbf{(a)} Predictability, reconstructability, \textbf{(b)} causal decoupling and downward causation under coarse-graining, for an Ising-Glauber dynamics with three-body interactions.
    \textbf{(c)} distribution of dynamical O-information for three different types of node triplets: higher-order triangles (h-or), pairwise triangles composed by three edges (cliques), and triplets of random nodes (random).
    The gray curves show the TDMI values for the null model.
    Curves and shaded areas represent respectively average $\pm$ standard deviation of 20 realizations of hypergraph and dynamics.
    The parameters of the simulations are as follows.
    Network: $N=300$ nodes divided into 20 communities of 15 nodes each, $p_{comm}=0.9$, number of edges: $E_2=800$, number of triangles: $E_3=400$.
    The coupling parameters of the Ising model are $\gamma_1 = 0.7, \ \gamma_2 = 0.5$ ($T=5000$ time steps).}
    \label{fig:Ising_hor}
\end{figure}

Overall, the information landscape of higher-order systems is equivalent to the one observed for standard pairwise networks (fig. \ref{fig:Ising_hor}a-b), with increasing predictability and decreasing reconstructability across coarse-graining.
Notably, the reconstruction score for higher-order interactions $\mathcal{J}_3$ shows the same behavior as for pairwise edges $\mathcal{J}_2$, generalizing the trade-off between prediction and reconstruction to systems with group interactions.

The reason why the distinction between higher- and lower-order triangles disappears progressively is elucidated by Fig. \ref{fig:Ising_hor}c.
Coarse-graining makes the genuine three-body interactions drift towards lower synergy, whereas 3-cliques are driven towards lower redundancy.
Way before reaching the community scale all triangles look like triplets of random nodes from an informational point of view, impeding their distinction through $dO_3$.
This fact is consistent with our previous interpretation: nodes at the macroscale are decoupled from each other and their evolution is largely independent of the one of their neighbors.
Hence, both pairwise and higher-order correlations, as measured by information-theoretic quantities, are degraded by coarse-graining at fixed $T$.

\bibliographystyle{apsrev4-2}
\bibliography{refs_supp}